# Benefits and limits of physical priors in materials property prediction: a calibration framework

Xi Chen[1,2,*], Dan Cao[3,1], Tai Guo[1,2], Zhilei Wang[4], Yan Sun[1,2], Xing-Qiu Chen[1,2,*], and Peitao Liu[1,2,*]

[1] School of Materials Science and Engineering, University of Science and Technology of China, Shenyang 110016, China

[2] Shenyang National Laboratory for Materials Science, Institute of Metal Research, Chinese Academy of Sciences, Shenyang 110016, China

[3] School of Materials Science and Engineering, Dalian University of Technology, Dalian, 116024, China

[4] Beijing Laboratory of Metallic Materials and Processing for Modern Transportation, Institute for Advanced Materials and Technology, University of Science and Technology Beijing, Beijing, 100083, China

*Corresponding author: cx525cx2023@126.com; xingqiu.chen@imr.ac.cn; ptliu@imr.ac.cn

## Abstract

Physical relations are widely used to guide materials property prediction, yet there is no general way to determine whether a relation should enter a model as a feature, a residual, a constraint, or not at all. Here, we develop and test a calibration framework that evaluates physical information against both data-only baselines and matched generic controls. Across constitutive-field, fatigue, temperature-dependent-property and Ni-superalloy creep tasks, the effects of physical information vary with training-set size, imposed relation, coupling interface and learner; closer physical agreement alone does not ensure lower prediction error. For fixed candidate predictions, we derive a squared-error decomposition that separates correction alignment with the baseline error from correction magnitude. This decomposition identifies when a correction improves prediction at full strength, should be weakened, or should be rejected. Calibration on separate material groups then provides a way to select the correction strength without using evaluation labels. In five Ni-superalloy transfer runs with source refitting and target-group reassignment, conservative calibration reduced the root-mean-square error of log-transformed creep lifetime by 7.93% on average and added 2.93 percentage points of gain over a matched generic control. These results make the contribution of physical information measurable and provide task-specific criteria for choosing and calibrating its role in materials prediction.

## Introduction

Materials models learn relationships among composition, processing, structure and properties from data that are often sparse and unevenly distributed.[1,2] This uneven coverage is most consequential when predictions are required for unfamiliar compositions, processing routes or service conditions.[3,4] Physical knowledge can help fill these gaps by encoding relationships that the data alone cannot resolve.[5] Yet adding physical information does not guarantee better predictions: it may duplicate an existing feature, impose a correction that is too large, or constrain training in ways that conflict with the data. The central challenge is therefore to determine not only whether a physical relation is accurate, but also how its form and strength interact with the learner.

Theory-guided learning and hybrid modelling incorporate scientific knowledge through input representations, model structures or training objectives.[6,7] Materials examples include composition-based attributes for predicting inorganic properties,[8] microstructure and phase-transformation features for temperature-dependent alloy strength,[9] statistical-mechanical descriptions of glass structure,[10] physical temperature dependences for viscosity,[11] and physics-informed Bayesian optimization of semiconductor growth beyond sampled conditions.[12] Recent materials design studies use center-environment descriptors,[13] physicochemical-factor screening,[14] hybrid data-driven and knowledge-enabled hardness models,[15] and interatomic-energy models.[16] Together, these studies show that physical descriptions can augment data-driven models. However, they leave an important practical question unresolved: when a physical approximation is imperfect, how does coupling it to a given learner affect prediction error?

A physical prior is necessarily an approximation of observed material behavior. Constitutive and phenomenological relations describe selected mechanisms within well-defined material states, so discrepancies can reflect omitted mechanisms, uncertain parameters and experimental variation.[17] A learned correction can, for example, reduce systematic errors in a simplified glass-structure model,[10] while evolving strengthening mechanisms motivate the use of temperature-dependent representations for high-temperature alloys.[9,18] These examples also point to a subtlety: an imperfect physical relation may still provide a useful representation. To understand when this happens, the accuracy of the physical prior must be assessed separately from the way in which the learner uses it.

The coupling interface determines how physical information influences the model. A physical feature augments the input vector, residual learning changes the response that the model must learn, and a constraint restricts the outputs or modifies the training objective.[7] Other hybrid approaches combine learning with Landau theory for electrocaloric design[19] and the Slack model for thermal conductivity prediction.[20] Physics-informed neural networks, for example, enforce governing equations during training.[21] However, imbalanced gradients and unequal convergence rates among loss terms can make such models difficult to optimize.[22,23] More generally, choices across the materials-learning workflow affect predictive performance.[24,25] Thus, a fair assessment must vary the interface, learner, training-set size and coupling strength, and test whether closer physical agreement actually improves prediction.

A second challenge is deciding what an observed improvement means. Materials benchmarks show that algorithm rankings depend on the task and data scale,[26] while data imbalance, redundancy and evaluation design can also shift reported performance.[27-29] Because adding a descriptor or a residual correction changes the model itself, comparison with a data-only baseline measures the benefit of the complete scheme. A complementary comparison with a generic transformation that matches the relevant modelling operations tests whether the chosen physical form adds value beyond that modelling change. Reporting both comparisons is necessary to clarify what the evidence supports.

Prediction errors provide a common basis for interpreting these comparisons. Forecast combination has shown that weights informed by joint prediction errors can reduce mean-squared loss,[30] and stacked generalization extended this idea by learning combinations from held-out predictions.[31] For fixed baseline and candidate predictions, an expansion of the squared loss is thus essential for separating the direction of a correction from its magnitude. This distinction explains why a useful correction can become harmful when applied too strongly. Connecting these quantities to prior mismatch, coupling choices and material conditions can therefore explain both performance gains and failures, including gains over matched controls.

Building on this framework, we systematically compare how physical information affects materials prediction across the imposed relation, training-set size, coupling interface and learner (see Fig. 1). We first reveal when gains reverse, and then use matched controls to separate the total benefit of a modelling scheme from the additional value of its physical form. We derive a risk decomposition that links these outcomes to the direction and amplitude of the correction, and we test whether calibration on separate groups can turn the resulting diagnostics into a guide for the applied strength. Finally, through repeated Ni-superalloy transfer runs and a stress-stratified analysis, we assess whether the gains persist across refits and how they vary with material conditions.

# Results

## Metrics for total gain and extra gain over a matched control

Let $E_0$, $E_{\text{phys}}$ and $E_{\text{ctrl}}$ denote the prediction errors of the data-only baseline, the physical scheme and the matched generic control, respectively. Within each comparison, all three errors are calculated for the same target, test units and aggregation rule. We use two complementary measures:

$$G_{\text{total}} = 100 \frac{E_0 - E_{\text{phys}}}{E_0} \qquad G_{\text{extra}} = 100 \frac{E_{\text{ctrl}} - E_{\text{phys}}}{E_0} \quad (1)$$

Here, $G_{\text{total}}$ is the percentage reduction in error relative to the data-only baseline. $G_{\text{extra}}$ is the additional reduction relative to the selected control, expressed in percentage points of the same baseline error. Thus, the two measures share a denominator but answer different questions: how much does the complete scheme improve on data-only learning, and how much of that gain is associated with the selected physical form? Table 1 summarizes these measures and defines the mismatch, alignment and amplitude diagnostics used below (see Methods, “Study design and data provenance”).

**Table 1 | Gain measures and correction diagnostics.** $E_0$, $E_{\text{phys}}$ and $E_{\text{ctrl}}$ are the errors of the data-only baseline, physical scheme and matched control. For baseline prediction $b$, candidate prediction $p$ and target $y$, $e = b - y$ is the baseline error and $d = p - b$ is the candidate correction. $\mathbb{E}$ denotes an average under the specified evaluation weights, the superscript $^T$ denotes transpose, and $\Vert\cdot\Vert$ is the Euclidean norm. Further details are given in the Methods section. Note that these diagnostics apply to fixed predictions, while prospective use requires calibration on separate data and evaluation on held-out predictions.

| Quantity | Definition | Meaning |
| --- | --- | --- |
| $G_{\text{total}}$ | $100(E_0 - E_{\text{phys}})/E_0$ | Total percentage error reduction |
| $G_{\text{extra}}$ | $100(E_{\text{ctrl}} - E_{\text{phys}})/E_0$ | Extra gain over the selected control, in baseline-error percentage points |
| $\varepsilon_{\text{p}}$ | Normalized out-of-fold Sines–Basquin RMSE | Empirical prior mismatch, including approximation, estimation, noise and unmodelled variation |
| $R_0$ | $\mathbb{E}[\Vert e\Vert^2]$ | Baseline squared risk |
| $C_\Delta$ | $\mathbb{E}[e^{\text{T}}d]$ | Correction–error cross-moment; a negative value supports a positive correction direction |
| $D$ | $\mathbb{E}[\Vert d\Vert^2]$ | Mean squared correction magnitude |
| $A$ | $-C_\Delta/\sqrt{(R_0D)}$ | Normalized alignment; defined for positive baseline risk and correction magnitude |
| $s$ | $\sqrt{(D/R_0)}$ | Correction amplitude relative to baseline error |
| $q$ | $-C_\Delta/D = A/s$ | Unconstrained optimal mixing weight; full use improves fixed squared risk when $q > 1/2$ |
| $w$ | $f(w) = b + wd, 0 \leq w \leq 1$ | Applied output mixing weight; 0 retains the baseline and 1 uses the candidate |
| $q_{\text{cal}}$ | Calibration-set estimate of $q$ | Selects a mixing weight without test labels |

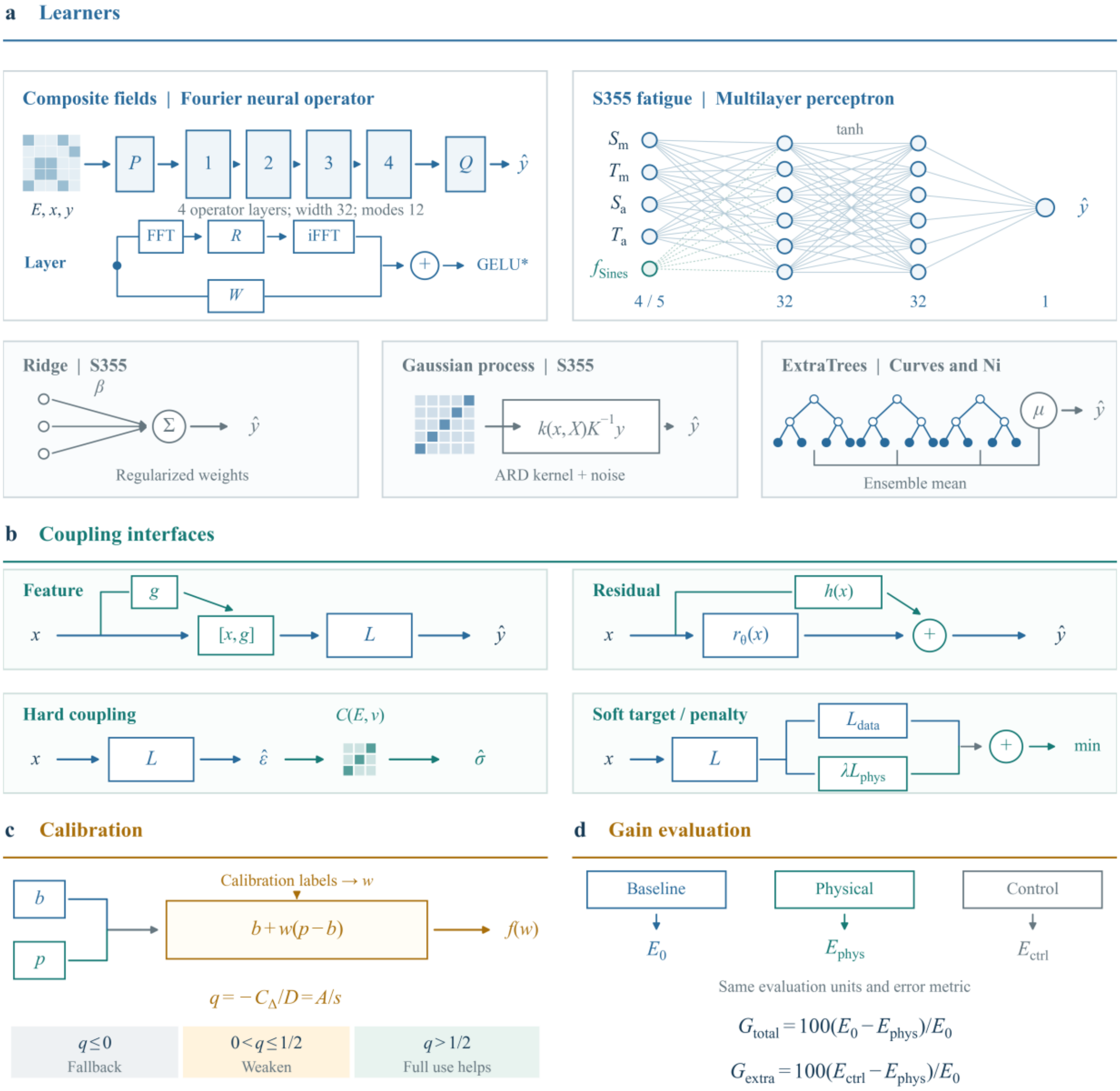

**Figure 1 | Coupling physical information to learning and evaluating its benefit.** **a**, Learners used in this study. The Fourier neural operator (FNO) takes Young’s modulus $E$ and coordinates $x$ and $y$ as inputs; $P$ and $Q$ are the lifting and output-projection maps. FFT/iFFT denote the fast Fourier transform and its inverse, and $R$ and $W$ are learned spectral and local weights. GELU is the Gaussian error linear unit, applied after the first three layers (asterisk). Hats denote predictions. The multilayer perceptron (MLP) takes $S_m$, $T_m$, $S_a$ and $T_a$ as mean normal, mean shear, alternating normal and alternating shear stresses; $f_{Sines}$ is the optional physical feature. Hidden nodes are abbreviated. Ridge-regression coefficients are $\beta$, and $\Sigma$ denotes summation. In the Gaussian-process expression, $k(x, X)$ is the kernel vector between input $x$ and training inputs $X$; K is the covariance matrix including observation noise, and $y$ is the normalized training-target vector. ARD denotes automatic relevance determination, and $\mu$ is the tree-prediction mean. **b**, Input $x$ is augmented by descriptor $g$ or passed to residual learner $r_\theta$, parameterized by $\theta$, to correct physical baseline $h$. Learner $L$ predicts strain $\varepsilon$; constitutive matrix $C(E, \nu)$ maps strain to stress $\sigma$, where $\nu$ is Poisson's ratio. $L_{data}$ and $L_{phys}$ denote the data and physical loss terms, weighted by $\lambda$; min denotes minimization. **c**, Baseline $b$ and candidate $p$ form mixed prediction $f(w)$, where $w$ is the calibrated output weight. The diagnostic $q = -C_\Delta/D = A/s$ separates fallback, weakening and full use for fixed squared risk when $D > 0$; full use ties the baseline at $q = 1/2$. Table 1 defines the moments. **d**, Shared evaluation yields total gain $G_{total}$ and extra gain $G_{extra}$ over the matched control. Fields, matrices and trees are schematic. Further details are given in the Methods section.

## Constitutive-coupling gains reverse with data quantity and the imposed relation

We first tested whether enforcing a local constitutive relation consistently improves field prediction. The controlled dataset contains 3,350 digital-composite configurations, each with $48 \times 48$ stress and strain fields.[32] We compared a data-only Fourier neural operator (FNO; denoted A0) with hard constitutive coupling (denoted A2) across six constitutive settings and three training-set sizes. The reference relation assumes plane strain and Poisson's ratio $v = 0.33$. With 1,800 training configurations, stress and strain errors decreased by 6.128% and 1.040%, respectively (Fig. 2**a,b**). The pattern reversed as data became scarcer: with 600 configurations, stress error decreased by 2.840% but strain error increased by 1.938%; with 150 configurations, both errors increased, by 1.727% and 6.785%, respectively (Fig. 2**c**). Details of the dataset split, FNO architecture, constitutive implementations and field-error definition are given in Methods, “Digital-composite models and metrics”.

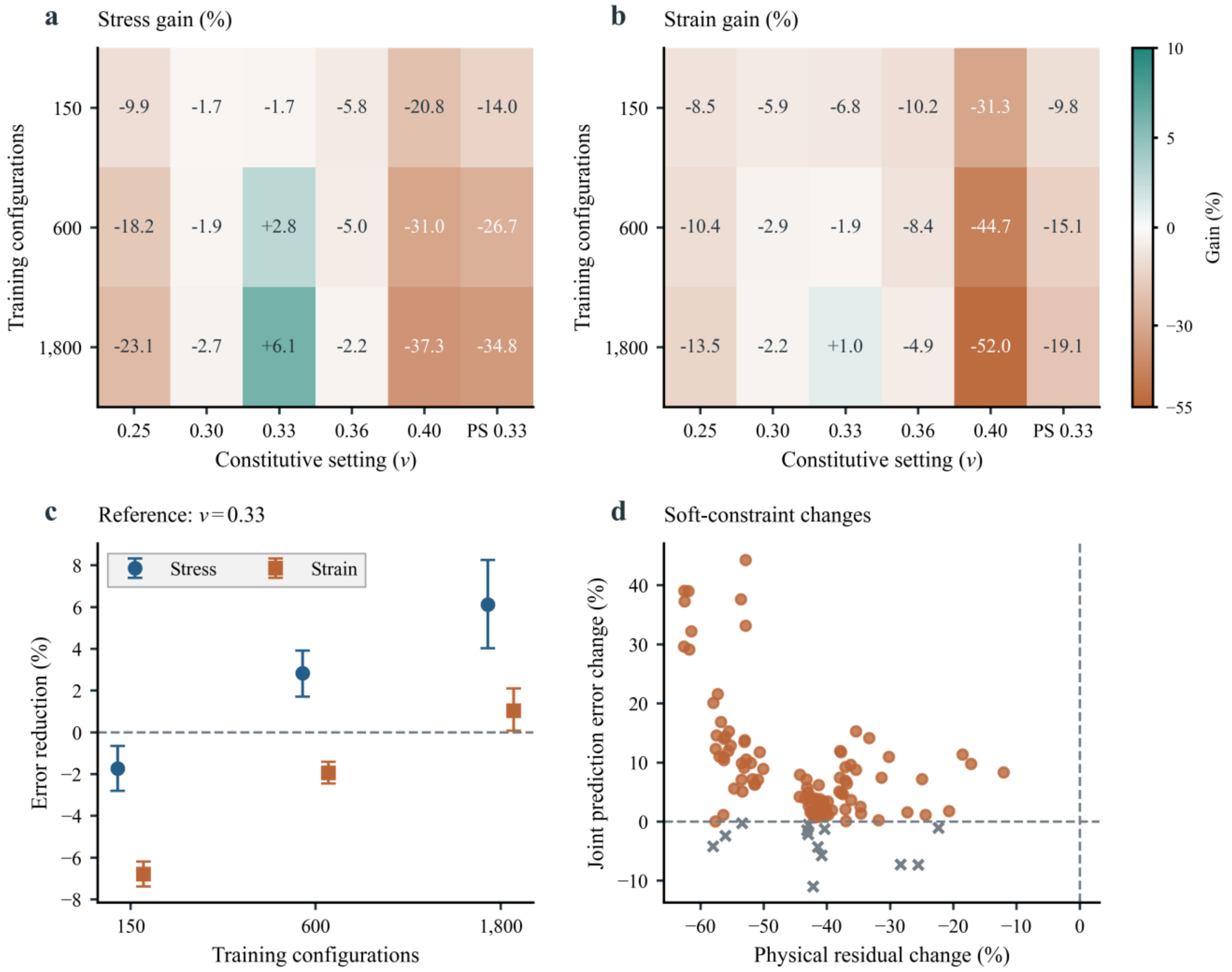

**Figure 2 | Constitutive-coupling gains depend on data quantity and the imposed relation.** **a,b**, Mean percentage reduction in stress and strain field error for 18 hard-coupling conditions. Columns show plane-strain settings at Poisson's ratio $v$; PS denotes plane stress. The shared color bar spans −55% to +10% and uses separate normalization on either side of zero; cell labels are rounded to one decimal place. **c**, Gains at the reference setting, $v = 0.33$. Points are means of three fixed seed-specific gains. Intervals use 100,000 paired resamples of the 500 complete test configurations, with Bonferroni adjustment across 36 endpoints. **d**, All 108 adjacent soft-constraint comparisons. Orange circles mark the 95 cases in which the physical residual fell while joint prediction error rose; grey crosses mark the other cases. Comparisons share models and are descriptive. Positive gain denotes error reduction.

The gain also depended on the imposed constitutive relation. With 1,800 training configurations, $v = 0.30$ produced negative gains for both outputs. Estimates at $v = 0.36$ were also negative, although the stress interval crossed zero. Even at the reference setting, one training seed gave a negative strain gain despite a positive mean across seeds (Supplementary Table S1). Details of the resampling procedure and the interpretation of uncertainty intervals and repeated-split results are provided in Methods, “Statistics and reproducibility”. Hard coupling therefore did not have a uniform benefit: its effect varied with the constitutive setting, training-set size and random seed.

The imposition method also affected the outcome. Projecting A0 outputs onto the reference constitutive subspace gave small positive gains at all three training-set sizes (Supplementary Fig. S1), whereas trained hard coupling changed sign as the training set shrank. In the soft-constraint tests, 95 of 108 adjacent increases in constraint strength reduced the physical residual but increased joint prediction error (Fig. 2**d**). This contrast shows that satisfying the local constitutive relation more closely was not, by itself, sufficient to improve prediction under the tested architecture and training protocol.

We checked whether the data-quantity and constitutive-setting contrasts depended on the epoch cap. Increasing the epoch cap from 360 to 720 epochs extended 7 of the 15 paired runs under the same stopping and learning-rate rules. All six aggregate gain signs were unchanged. Supplementary Fig. S5 and Tables S10–S11 show the paired comparisons, and Supplementary Fig. S8 reports all learning trajectories.

## A physical feature remains useful as prior mismatch increases

To separate prior accuracy from the coupling interface, we next analyzed 133 S355 multiaxial-fatigue records.[33] Mean and alternating normal and shear stresses were the inputs, and the target was base-10 logarithmic fatigue life. We compared the raw-input multilayer perceptron (MLP; denoted B0) with three ways of introducing physical information: a Sines-style feature (denoted B1), Sines–Basquin residual learning (denoted B2) and a soft physical target (denoted B3). All four models used the same repeated, nested training and evaluation splits. The Sines coefficient $\alpha_{\mathrm{S}}$ weights the mean normal-stress contribution to the descriptor; the reference value $\alpha_{\mathrm{S}} = 0.8$ follows the original study of this dataset. Descriptor definitions, learning-interface implementations and nested evaluation splits are detailed in Methods, “S355 descriptors and learning interfaces”.

At $\alpha_{\mathrm{S}} = 0.8$, adding the Sines feature reduced root-mean-square error (RMSE) by 10.796% (95% conditional interval, 5.366%–15.924%). By contrast, residual learning and the soft-target interface with training weight $\lambda = 1$ increased RMSE by 11.930% and 12.787%, respectively; both gain intervals were below zero (Fig. 3**a**,**b**). We quantified prior mismatch $\varepsilon_{\mathrm{p}}$ as the fitted physical baseline’s out-of-fold RMSE divided by the training-target standard deviation. As $\alpha_{\mathrm{S}}$ increased from 0.4 to 0.8 to 1.2, mismatch increased from 0.433 to 0.570 to 0.792. Yet feature gains remained positive—10.807%, 10.796% and 9.149%, respectively (Fig. 3**c**). Thus, over these tested settings, a less accurate physical baseline could still provide a useful input representation.

The Sines feature also exceeded the selected generic stress transformation, which matched it in added input dimension. The generic feature gave a 4.066% gain, while the Sines feature's additional gain was $G_{\mathrm{extra}} = 6.730$ percentage points (95% paired interval, 1.468–11.857; Fig. 3d). Both comparisons are based on a baseline mean-repeat RMSE of 0.200; the physical-feature RMSE was 0.178. This result supports the added value relative to this specific generic transformation. Supplementary Table S9 also reports the control-normalized improvement of 7.015%.

Allowing inner validation to select $\lambda$ jointly with regularization largely removed the penalty from the soft target. The selector chose $\lambda = 0$ in 11 of 15 outer folds and $\lambda = 0.01$ or 0.1 in the other four. The selected model’s gain was −0.225% (95% conditional interval, −0.724% to 0.167%), compared with −56.895% at fixed $\lambda = 10$ (Supplementary Fig. S6 and Table S12). Validation therefore reduced the harmful effect of soft coupling by shifting its strength towards the data-only baseline, while the feature-based interface retained a positive gain.

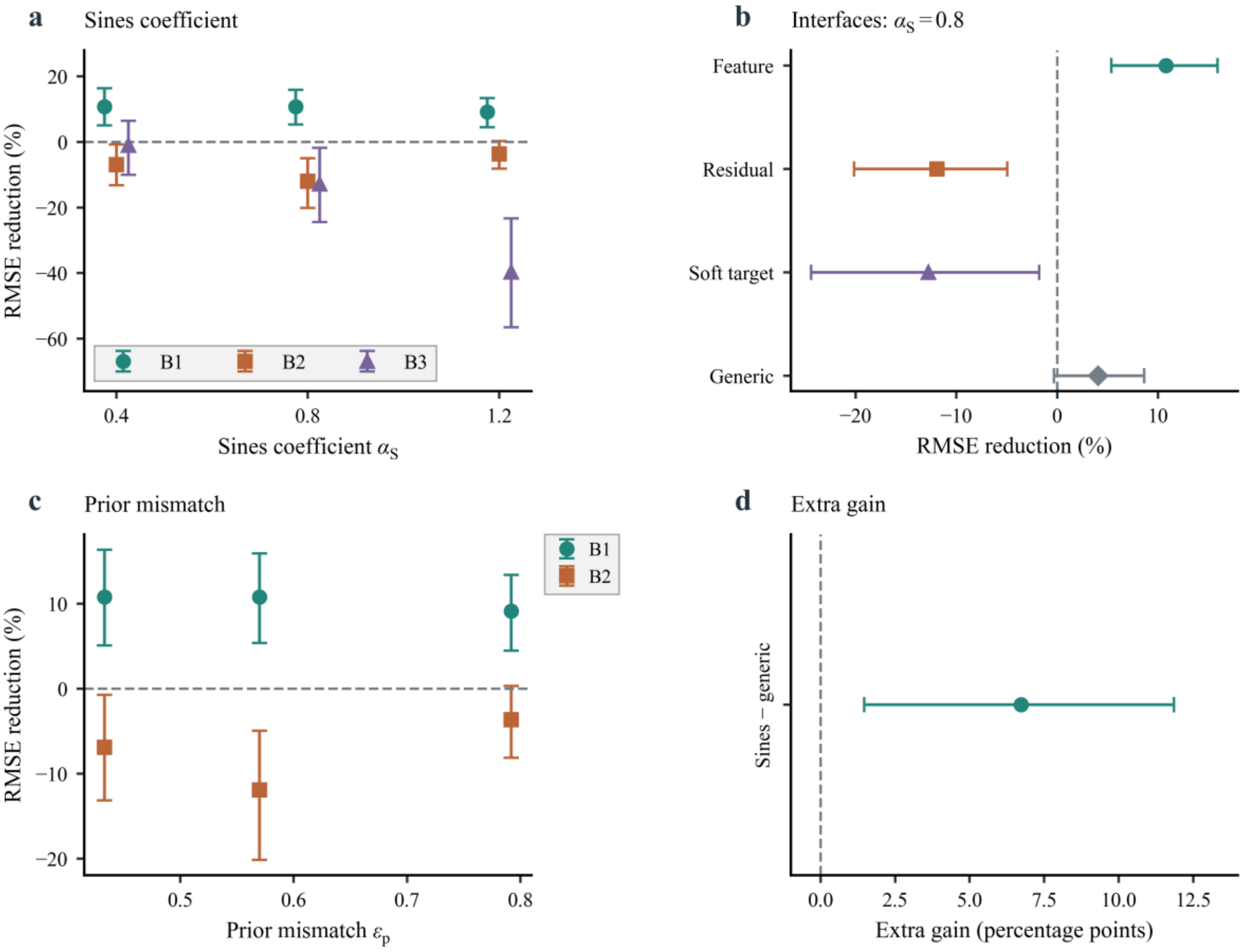

**Figure 3 | S355 fatigue prediction shows interface-dependent benefits of physical information.** **a**, MLP gains at three Sines coefficients $\alpha_S$ for feature B1, residual B2 and soft-target B3 with $\lambda = 1$. **b**, Results at the reference value $\alpha_S = 0.8$, including the generic-feature control. **c**, Feature and residual gains versus normalized prior mismatch $\varepsilon_p$. **d**, Extra gain of the Sines feature over the selected generic feature, expressed in percentage points of the common baseline error; the paired interval recomputes this denominator for every draw. The control-normalized ratio is reported in Supplementary Table S9. Points show the mean of three repeat RMSEs over the 133 original records. Intervals are unadjusted 95% paired percentiles from 3,000 original-record resamples, keeping repeat predictions together and conditioning on fitted out-of-fold predictions.

## Interface gains vary with the baseline learner

The S355 results also show that the value of each interface depends on the learner (Fig. 4). Ridge regression gained 57.955% from the feature and 54.376% from residual learning. However, its raw-input RMSE was 0.565, substantially higher than the MLP’s 0.200 and GPR’s 0.195, so these large relative gains did not make ridge the most accurate model in absolute terms. For Gaussian-process regression (GPR), feature and residual gains were 3.218% and −1.337%, respectively, and both intervals crossed zero.

This learner dependence was clearest for residual learning: it was strongly beneficial for ridge, harmful for the MLP and unresolved for GPR. The feature had a positive point estimate for all three learners, although its magnitude and uncertainty varied. These comparisons show why a physical representation should be assessed with its baseline learner and why relative gain should be considered alongside absolute error and split-level variation.

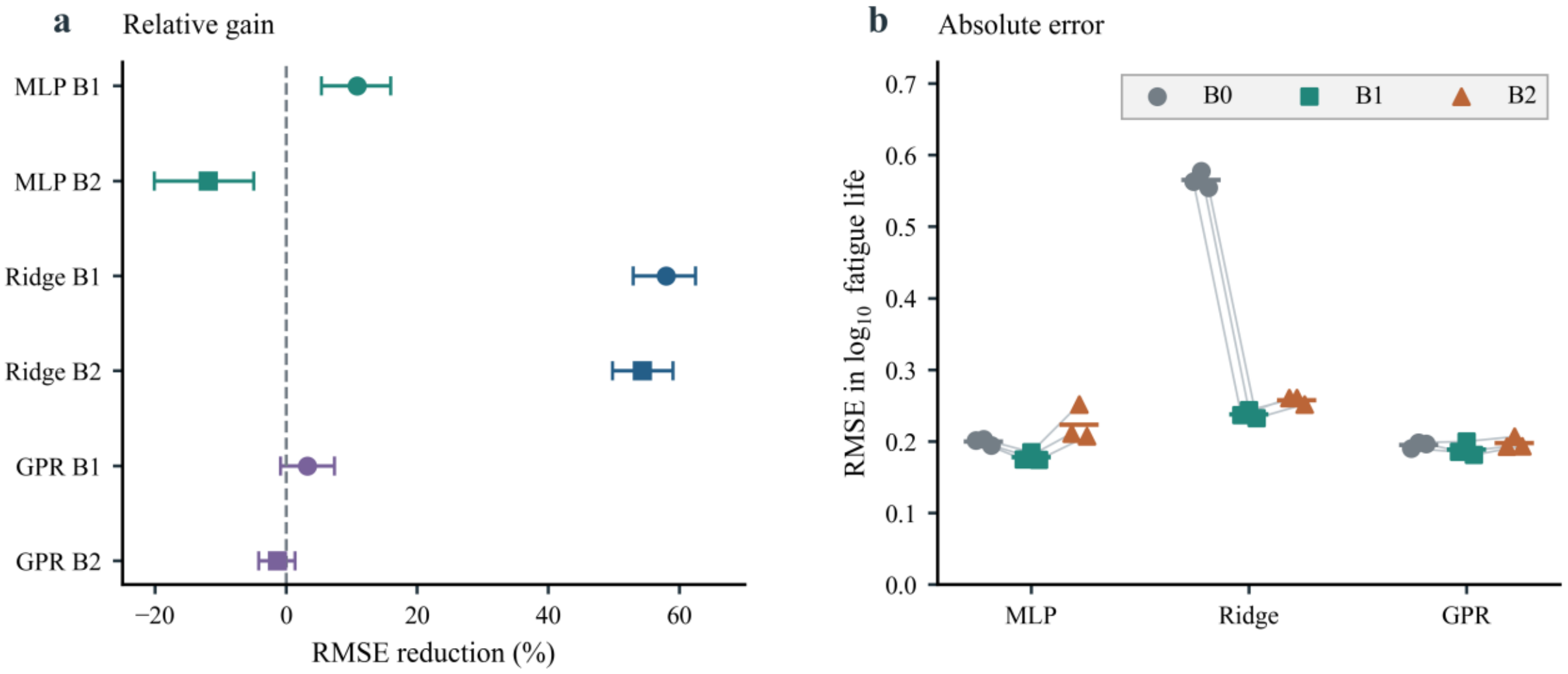

**Figure 4 | Relative gain and absolute accuracy depend on the learner. a**, Feature B1 and residual B2 gains relative to each learner’s raw-input baseline B0. Circles denote B1 and squares denote B2. Conditional 95% paired original-record bootstrap intervals use 133 records, with 3,000 resamples for MLP and 10,000 for ridge and GPR; intervals are unadjusted. **b**, Individual RMSEs from three split repeats for B0, B1 and B2. Thin lines connect matching repeat identifiers within a split, and horizontal marks show means. The repeats reuse the same original records.

## Correction direction and amplitude distinguish full use from weakening

The preceding comparisons show that a physical scheme can help or harm depending on the learner. We next ask whether the correction it produces can be used at reduced strength to retain a benefit. For fixed predictions in a common output space, let $b$, $p$ and $y$ denote the baseline prediction, candidate prediction and observed target. The baseline error is $e = b - y$, and the candidate correction is $d = p - b$. A mixed prediction $f(w) = b + wd$ applies the correction with output weight $w$: $\mathrm{w} = 0$ retains the baseline, whereas $\mathrm{w} = 1$ uses the full candidate. Its squared risk is $R(w) = \mathbb{E}[\|f(w) - y\|^2]$, and the baseline risk is $R_0 = \mathbb{E}[\|e\|^2]$. Expanding the squared norm gives the exact identity:

$$R(w) - R_0 = 2wC_\Delta + w^2 D, \quad C_\Delta = \mathbb{E}[e^{\mathrm{T}} d], \quad D = \mathbb{E}[\|d\|^2]. \qquad (2)$$

Here, $\mathbb{E}$ denotes averaging under the specified evaluation weights, superscript $^T$ denotes transpose, and $\|\cdot\|$ is the Euclidean norm. $C_\Delta$ measures the alignment between the correction and baseline error, while $D$ is the mean squared correction magnitude. For $D > 0$, $q = -C_\Delta/D$ is the unconstrained optimal mixing weight. When $q > 0$, some positive application of the correction can lower risk; full use lowers risk only when $q > 1/2$. If $0 < q < 1/2$, a weaker correction can help even though full use is harmful. At $q = 1/2$, full use and the baseline have equal risk. These conditions are exact for fixed candidates under the stated squared-risk definition. The output weight $w$ is distinct from training penalty $\lambda$, which changes the candidate during learning. The calibration procedures and decision rules used to select the mixing weight are described in Methods, “Fixed-candidate risk and calibration rules”.

The fixed S355 out-of-fold predictions illustrate three different risk regimes (Fig. 5**a**,**b**): MLP B2 has $q = -0.014$, GPR B2 has $q = 0.348$, and MLP B1 has $q = 1.422$. Normalized alignment $A = -C_\Delta/\sqrt{(R_0 D)}$ and relative correction amplitude $s = \sqrt{(D/R_0)}$ yield $q = A/s$, separating correction direction from size. These retrospective diagnostics are based on pooled squared risk over repeated out-of-fold predictions; S355 performance is reported separately as mean-repeat RMSE. In a prospective setting, $q_{\mathrm{cal}}$ is estimated from separate calibration labels before the selected weight is applied to held-out predictions.

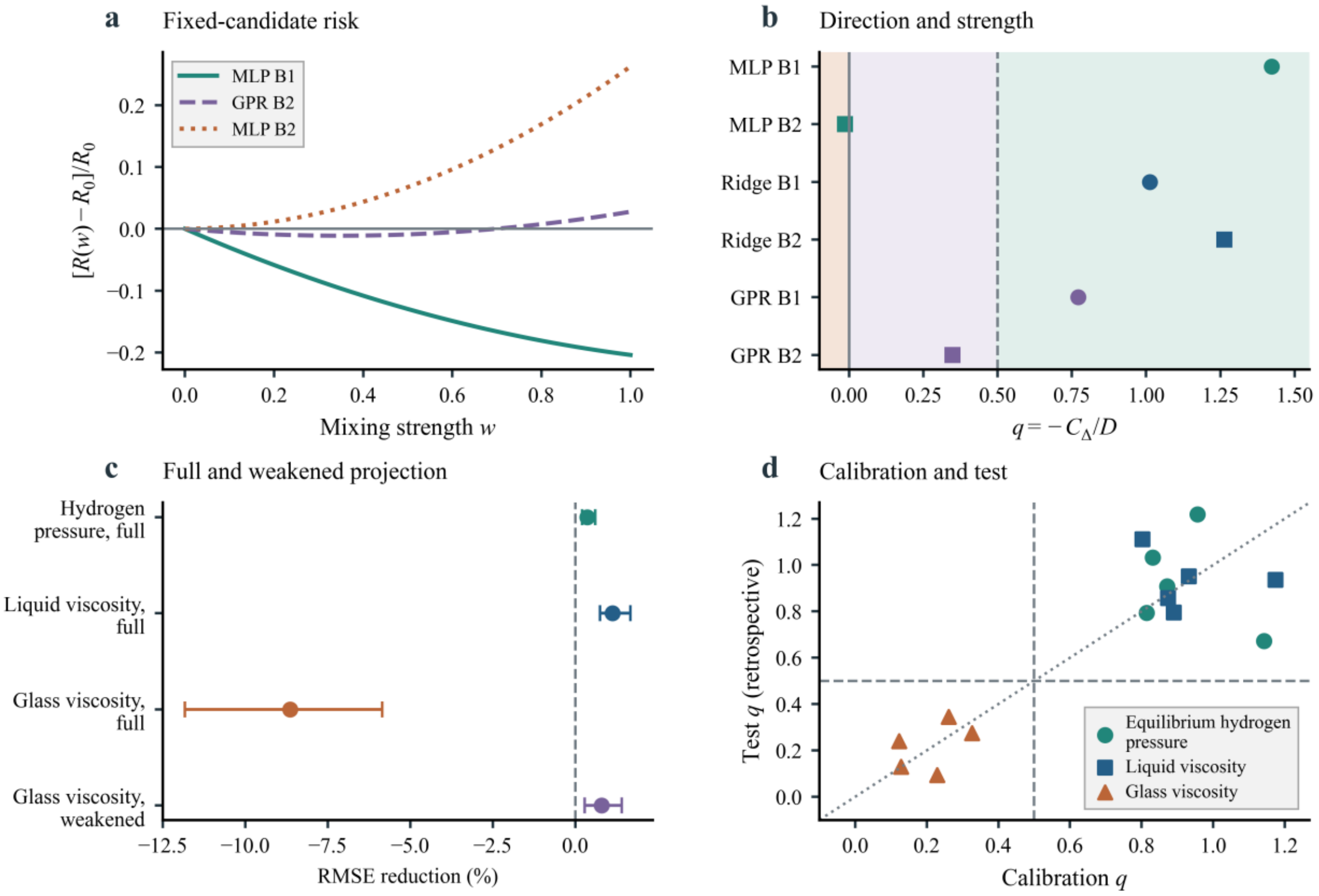

**Figure 5 | Correction direction and amplitude guide calibrated mixing.** **a**, Exact normalized squared-risk curves for three fixed S355 candidates; $R(w)$ is risk, $R_0$ is baseline risk and $w$ is the mixing weight. **b**, The six learner–interface diagnostics $q = -C_\Delta/D$. Shading marks $q \leq 0$, $0 < q < 1/2$ and $q > 1/2$; at $q = 1/2$, full use ties the baseline. Panels **a**,**b** use observed targets retrospectively and 399 pooled repeated out-of-fold rows. **c**, Group-balanced gains for full inverse-temperature projection and calibrated weakening of the glass projection. Intervals are 95% paired percentiles from 5,000 group resamples across 77 hydrogen-pressure compositions, 309 liquid-viscosity molecules and 847 glass compositions. **d**, Fifteen calibration–test fold pairs across these tasks. The dotted diagonal denotes equality; dashed lines mark $q = 1/2$. Test $q$ is retrospective, and folds share data and models.

Temperature-dependent property curves provide a second test of calibrated weakening.[11,34,35] Full inverse-temperature projection improved group-balanced RMSE by 0.365% for equilibrium hydrogen pressure and 1.126% for liquid viscosity. For glass viscosity, however, full-strength projection increased RMSE from 0.917 to 0.996, a gain of −8.645%. Calibrated weakening on separate groups reduced RMSE to 0.910, recovering a positive gain of 0.803% (Fig. 5**c**). Thus, the glass correction contained a useful component, but applying it at full strength was counterproductive. Figure 5**d** compares calibration and retrospective test diagnostics across curve folds. Supplementary Table S8 and Figs. S2–S3 report absolute errors and the full strategy comparisons. The curve datasets, group-wise splits and projection procedures are described in Methods, “Temperature-dependent curve evaluation”.

## Related-source transfer reveals extra gain and a group-level trade-off

With the correction diagnostics established, we next tested whether calibrated physical information adds value during transfer between two related Ni-superalloy creep datasets.[18,36] Models were fitted to 596 source records from 319 composition groups. We removed one near-overlapping composition group, leaving 152 target records from 64 groups. The physical temperature–stress basis and generic trend control were matched in their number of terms, ExtraTrees residual learner and source training data. In each target round, one fold provided labels for calibration and a separate fold provided labels for evaluation. The target-group screening, source-to-target splits, calibration procedure and repeated-transfer protocol are described in Methods, “Ni-superalloy transfer protocol”.

In the original evaluation, the pre-specified conservative physical scheme reduced group-balanced RMSE from 0.381 to 0.358 on the $\log_{10}(\text{life}/h)$ scale. This corresponds to $G_{\text{total}}$ = 5.861% (95% conditional interval, 3.802%–7.830%). The generic scheme gained 4.246%, leaving $G_{\text{extra}}$ = 1.615 percentage points (0.947–2.485; Fig. 6**a**). Because both gains use the same baseline denominator and aggregation rule, total gain equals the generic-control gain plus the extra gain.

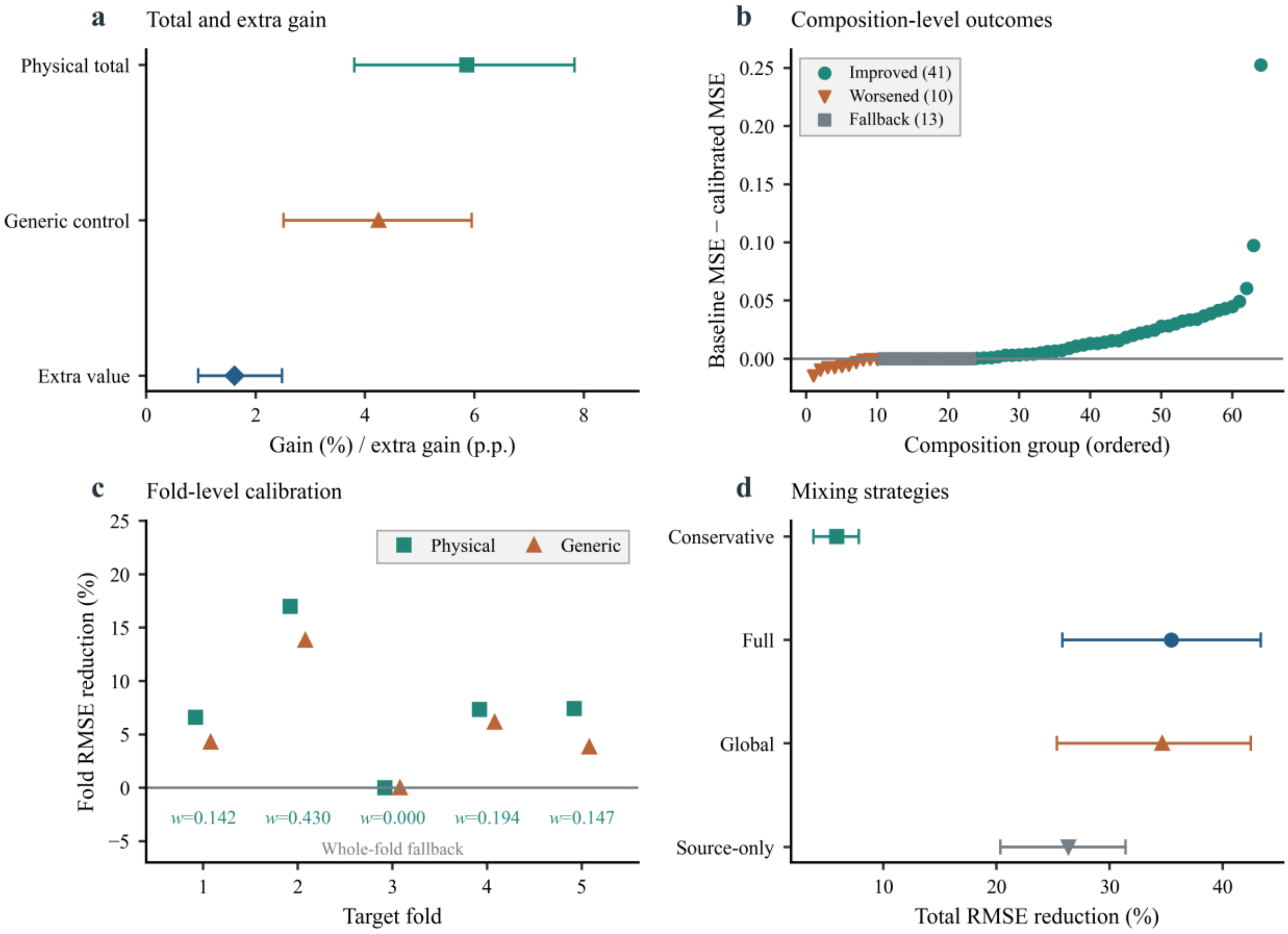

**Figure 6 | Ni transfer separates total gain, extra value and group outcomes. a**, Conservative physical gain, generic-control gain and their common-baseline difference; p.p. denotes percentage points. **b**, Mean squared error (MSE) reductions for all 64 target composition groups after conservative fold weighting, ordered by reduction. Grey points are the 13 groups in test fold 3, whose shared weight was zero. **c**, Physical and generic conservative gains across the five target folds; labels give physical mixing weights $w$. Group outcomes in b follow this fold-level decision. **d**, Total gains for conservative, full, global and source-only strategies; group-loss comparisons appear in Supplementary Table S6. Intervals in **a,d** are unadjusted 95% paired composition-group percentiles from 5,000 draws, conditional on fixed predictions and weights. The target contains 152 records, and each composition group is tested once.

The additional value persisted across five source refits and new assignments of target groups. All five runs retained positive total and extra gains (Supplementary Fig. S7 and Table S13). Mean $G_{\text{total}}$ was 7.934%, with a between-run standard deviation (s.d.) of 2.202 percentage points; mean $G_{\text{extra}}$ was 2.934 percentage points, with a standard deviation of 1.171. A sensitivity analysis that used a common random seed for all three learners also retained positive gains, averaging 7.729% total gain and 2.721 extra percentage points. Within this matched-control design, the selected physical basis therefore added value across the repeated runs.

Conservative calibration traded some average improvement for a smaller observed worst-group loss. In the original evaluation, 41 of 64 target groups improved, 10 deteriorated and 13 retained baseline performance (Fig. 6**b,c**). All unchanged groups were in test fold 3, for which the shared weight was zero. Full use and global calibration produced larger total gains of 35.430% and 34.646%, respectively (Fig. 6**d**). However, their maximum group-mean-squared-error (MSE) increases were both 0.063, compared with 0.014 under conservative mixing (Supplementary Table S6). Source-only calibration gave a 26.341% total gain but −0.313 percentage points of extra gain (Supplementary Fig. S4). The repeated runs showed the same trade-off between average gain and the largest observed group loss. Maximum group MSE increases ranged from 0.005 to 0.013 with conservative mixing, compared with 0.067 to 0.088 under full use (Supplementary Table S14).

Calibration direction was not equally reliable for every candidate. The criterion $q_{\mathrm{cal}} > 1/2$ agreed with observed full-use outcomes in 11 of 15 candidate–fold comparisons, whereas an always-positive rule agreed in 13. Agreement was 5/5 for each residual candidate but only 1/5 for the physical-only candidate (Supplementary Fig. S3). In this evaluation, direction disagreements were concentrated in the physical-only endpoint. For the repeated physical-residual runs, all 25 calibration–test pairs supported full use (Supplementary Fig. S7). This consistency supports the beneficial direction for those evaluated pairs. However, the broader candidate comparison shows that calibration direction cannot be assumed reliable for every physical scheme. The source-Ni endpoints and the construction of the calibration–test direction checks are detailed in Methods, “Source-Ni direction checks”.

## Stress conditions connect correction geometry to realized gain

To examine whether correction geometry varies with a material condition, we stratified the Ni-transfer results by mean stress (Fig. 7). We used the source-record median of 163.5 MPa to define lower- and higher-stress strata, containing 27 and 37 composition groups, respectively. Their condition-level $q$ values averaged 1.332 and 1.409. Mean alignment $A$ was 0.809 and 0.780, while mean relative amplitude $s$ was 0.607 and 0.554. Thus, $q = A/s$ shows how correction direction and size together determine the diagnostic across these two strata.

Under calibrated fold weights, aligned corrections contributed 15.25% and 17.57% of baseline MSE in the lower- and higher-stress strata, respectively. The corresponding amplitude costs were 1.99% and 1.75%, giving RMSE gains of 6.93% and 8.29%. We calculated each decomposition and square-root transformation within a run before averaging (Supplementary Table S15). This descriptive analysis links a defined stress condition to correction geometry and realized gain, but it cannot isolate stress from covarying temperature, composition or sampling conditions. The stress stratification and the decomposition of RMSE gain into aligned benefit and amplitude cost are described in Methods, “Material-condition decomposition”.

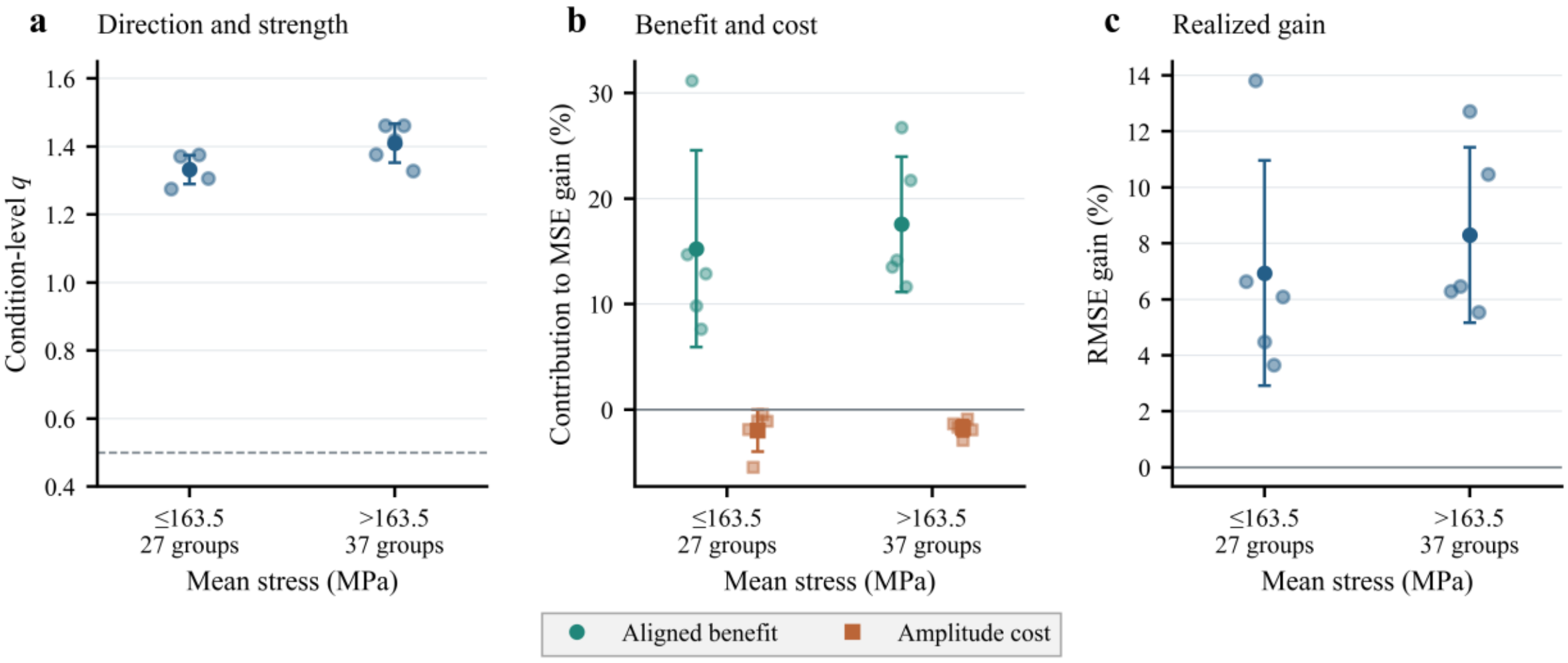

**Figure 7 | Stress conditions connect correction geometry to realized gain.** The source median of 163.5 MPa divides target compositions by mean stress into 27 lower-stress and 37 higher-stress groups. **a**, Retrospective condition-level $q = -\mathrm{mean}(C_\Delta)/\mathrm{mean}(D)$, with equal group weights; the dashed line marks $q = 1/2$. b, Aligned benefit $-2\mathrm{mean}(wC_\Delta)/R_0$ and the negative contribution of amplitude cost $-\mathrm{mean}(w^2D)/R_0$, in percent. Their sum is the relative MSE reduction under calibrated fold weights. **c,** Corresponding group-balanced RMSE gain. Small markers show all five refitting and reassignment runs; large markers and error bars show the mean ± one between-run standard deviation. Diagnostics and nonlinear transformations are calculated within each run before aggregation. Test moments describe observed corrections; separate calibration groups set the weights. Source data also include alignment $A$, relative amplitude $s$ and the exact risk decomposition.

# Discussion

Across the tasks examined here, we find that physical information did not have a uniform effect on prediction. Its value depended on how it was represented, how strongly it influenced learning, and which learner and data regime were used. Hard constitutive coupling, for example, changed from beneficial to harmful as the training set became smaller, while the Sines feature improved fatigue prediction even as the mismatch of the corresponding physical baseline increased. Residual learning and soft physical targets produced different outcomes from feature-based input representations. Together, these results show why physical plausibility alone cannot establish whether a model will predict well: the relevant question is how a particular physical relation interacts with a particular learning setup.

The squared-error decomposition provides a direct way to examine that interaction for fixed predictions. It separates the alignment of a correction with the baseline error from the correction’s magnitude, explaining why a correction can point in a useful direction yet worsen prediction when applied too strongly. This distinction gives a practical interpretation to the risk regimes identified by $q$: a candidate may be used at full strength, weakened, or set aside in favor of the baseline. The mismatch proxy $\varepsilon_{\mathrm{p}}$ addresses a related but distinct issue. It measures the empirical error of the fitted physical baseline on held-out predictions, including approximation error, parameter-estimation error, measurement noise and unmodelled variation. It therefore does not, by itself, determine whether the correction learned from that baseline will improve prediction. The two diagnostics answer different questions: how well the prior represents the observations, and whether the candidate correction reduces the learner’s prediction error.

Calibration turns this diagnosis into a prospective procedure by estimating correction strength from groups held apart from evaluation. The Ni-transfer results show how this can preserve an average gain while limiting the largest observed group-level loss. However, calibration is not a universal switch for accepting or rejecting a physical scheme. Across the candidate–fold comparisons, the criterion $q_{\mathrm{cal}} > 1/2$ agreed with full-use outcomes in 11 of 15 cases, while an always-positive rule agreed in 13 of 15; the direction was more consistent for the physical-residual candidate than for the physical-only candidate. By contrast, all 25 calibration–test pairs in the repeated physical-residual runs supported full use. This variation shows that the reliability of a calibration rule depends on the candidate and evaluation setting, and should itself be checked.

Matched generic controls further clarify what a reported gain means. $G_{\mathrm{total}}$ measures the improvement of the complete modelling scheme over data-only learning, whereas $G_{\mathrm{extra}}$ measures its additional gain over a selected control that matches specified modelling operations. In the S355 analysis, the control matches the added input dimension; in the Ni transfer, it matches the trend dimension, residual learner and source data. These comparisons support claims about the added value of the physical form relative to those particular controls. They do not establish that the physical form is superior to every possible generic transformation. This distinction matters because adding a descriptor or residual changes the model as well as introducing physical information.

The evidence spans constitutive fields, fatigue, temperature-dependent curves and related-source creep transfer, but these tasks have different targets, data structures and error definitions. Their absolute error values should therefore not be ranked against one another. The FNO comparison also changes the output parameterization: A0 predicts six field components, whereas A2 predicts strain and derives stress through the constitutive relation. Thus, the observed differences reflect the complete coupling scheme and cannot be attributed to the physical constraint alone. Similarly, the stress-stratified Ni analysis is descriptive: stress covaries with temperature, composition and sampling conditions, so the results do not establish stress as the cause of the observed differences in correction geometry.

Several limits define the scope of the conclusions. For instance, the Ni source and target datasets are related published datasets, and laboratory or heat identifiers are unavailable. Therefore, the transfer results are not an independent experimental validation across unrelated sources. Bootstrap intervals condition on fitted predictions and calibration weights, while repeated runs reuse groups and are not independent materials experiments. In addition, the fatigue and creep errors are measured on logarithmically transformed lifetime scales. Assessing engineering relevance will require errors on the original lifetime scale and application-specific tolerances. Independent datasets and experiments will be needed to establish how well the framework transfers across material sources and conditions.

In conclusion, the central contribution of this work is an operational basis for evaluating physical information in materials prediction. For a specified task and learner, the framework addresses whether a candidate improves held-out predictions, whether its physical form adds value over a matched modelling change, and whether the correction should be applied fully or at reduced strength. This approach makes the role of physical knowledge measurable while keeping the conclusion tied to the data, model and control used in each comparison.

# Methods

## Study design and data provenance

This study combines controlled constitutive interventions, repeated nested fatigue evaluation, grouped temperature-curve tests and related-source transfer. Each task has its own target and risk definition (Table 2), so comparisons are interpreted within, rather than across, tasks. Digital-composite data follow Rashid et al.;[32] S355 data and the Sines relation follow Layes and Tourki.[33] Equilibrium-pressure, liquid-viscosity and glass-viscosity data follow Verma and Joshi,[34] Chew et al.[35] and Cassar,[11] respectively. Ni source and target records follow Huang et al.[18] and Li et al.[36] All analyses use retained project data; no new physical specimens were measured.

**Table 2 | Tasks, evaluation designs and resampling units.** Counts refer to retained data. Repeated splits reuse records or groups and are not independent physical experiments.

| Task | Retained data | Evaluation | Resampling unit |
| --- | --- | --- | --- |
| Digital composite | 3,350 configurations; 48 × 48 fields | 500 test configurations; three training seeds | Complete configuration |
| S355 fatigue | 133 records | Three repeats × five outer folds × three inner folds | Original fatigue record |
| Equilibrium hydrogen pressure | 293 rows; 77 compositions | Five grouped train/calibration/test rounds | Composition |
| Liquid viscosity | 2,795 rows; 309 molecules | Five grouped train/calibration/test rounds | Molecule |
| Glass viscosity | 17,584 rows; 847 compositions | Five grouped train/calibration/test rounds | Composition |
| Ni creep transfer | Source 596 rows/319 groups; target 152 rows/64 groups | Source-only model fitting; five target rounds, repeated over five runs | Target composition |

## Digital-composite models and metrics

The 3,350 configurations were divided into a training pool of 2,350, a development set of 500 and a final test set of 500. Nested training subsets contained 150, 600 or 1,800 configurations and used seeds 101, 202 and 303. Inputs were standardized local elastic modulus and two spatial coordinates. Outputs were three stress channels and three engineering-strain channels. Training-subset means and root-mean-square stress and strain scales were fixed for normalization.

The FNO used width 32, 12 Fourier modes, four layers and padding 9. A0 predicted all six output channels, whereas A2 predicted strain and derived stress from the local isotropic constitutive matrix. Both models used the same normalized joint loss for supervised training. Here, $E$ denotes local Young's modulus and $\nu$ denotes Poisson's ratio. The stress components $\sigma_{xx}$ and $\sigma_{yy}$ are normal stresses, and $\tau_{xy}$ is shear stress; $\varepsilon_{xx}$ and $\varepsilon_{yy}$ are normal strains, and $\gamma_{xy}$ is engineering shear strain. The subscripts identify Cartesian directions $x$ and $y$. Under plane strain, $\sigma_{xx} = E[(1 - \nu)\varepsilon_{xx} + \nu\varepsilon_{yy}]/[(1 + \nu)(1 - 2\nu)]$; the expression for $\sigma_{yy}$ follows by exchanging $x$ and $y$. Under both plane assumptions, $\tau_{xy} = E\gamma_{xy}/[2(1 + \nu)]$. We tested plane strain at $\nu = 0.25$, 0.30, 0.33, 0.36 and 0.40, and plane stress at $\nu = 0.33$. For plane stress, $\sigma_{xx} = E(\varepsilon_{xx} + \nu\varepsilon_{yy})/(1 - \nu^2)$, with the symmetric relation for $\sigma_{yy}$.

Adam used a learning rate of 0.001, weight decay of 0.0001 and batch size of 32; the learning rate halved every 60 epochs. Development supervised loss selected checkpoints with a minimum improvement of 0.00001 and patience of 30 after epoch 80, within a 360-epoch cap. In the historical matrix, 164 tasks reached the budget termination check. The soft-coupled model A1 added $\lambda$ times the squared normalized constitutive residual to the joint loss. Comparing $\lambda = 0.01$, 0.1 and 1 gave two adjacent changes for each of six constitutive settings, three training-set sizes and three seeds, yielding 108 comparisons. Supplementary Data 8 (PDF, D01–D02) reports the hard-coupling and adjacent soft-constraint comparisons.

For each configuration, field error was measured by its Euclidean ($L_2$) norm divided by the corresponding target-field norm. These relative errors were then averaged over the test configurations separately for stress and strain. Each condition's gain was the mean of its three seed-specific percentage gains. The secondary projection used the same normalized output metric and local reference constitutive subspace. Its pointwise intervals are distinguished from the multiplicity-adjusted hard-coupling intervals.

The supplemental matrix increased the cap from 360 to 720 epochs while retaining initialization, partitions, architecture, optimization and validation stopping. It included A0 and reference A2 at $n = 150$ and 1,800, where $n$ denotes the number of training configurations. All three seeds were used, with three additional A2 runs at $\nu = 0.30$ and $n = 1,800$. All 15 checkpoints were fixed by SHA-256 hashes before final testing on the existing 500 held-out configurations. CPU evaluation agreed with saved MPS validation predictions within a relative tolerance of $10^{-4}$. Budget comparisons used matched test configurations and seed-specific gains throughout.

## S355 descriptors and learning interfaces

The inputs were mean normal stress $S_{\mathrm{m}}$, mean shear stress $T_{\mathrm{m}}$, alternating normal-stress amplitude $S_{\mathrm{a}}$ and alternating shear-stress amplitude $T_{\mathrm{a}}$, all in MPa. The subscripts $m$ and $a$ denote mean and alternating components. The target was base-10 logarithmic fatigue life in cycles. We define the effective stress $\varphi$ and its dimensionless Sines feature $f_{\mathrm{Sines}}$ as follows:

$$\varphi = [S_{\mathrm{a}}^2/3 + T_{\mathrm{a}}^2]^{1/2} + \alpha_{\mathrm{S}} S_{\mathrm{m}}/3, \quad f_{\mathrm{Sines}} = \log_{10}[\varphi/(1\ \mathrm{MPa})] \quad (3)$$

In equation (3), $\alpha_{\mathrm{S}}$ is a dimensionless coefficient weighting the mean normal-stress term; division by 1 MPa makes the logarithm’s argument dimensionless. The MLP used $\alpha_{\mathrm{S}} = 0.4$, 0.8 and 1.2, with 0.8 inherited from the source study. Within each training fold, a linear fit of base-10 logarithmic life against $f_{\mathrm{Sines}}$ defined the Sines–Basquin baseline. B1 appended $f_{\mathrm{Sines}}$ to the four stresses, B2 learned the residual from those stresses, and B3 used a quadratic soft target with $\lambda = 1$. The generic B1 control appended the base-10 logarithm of the Euclidean norm of the four stresses, with each stress expressed numerically in MPa. Regression coefficients, scalers and target moments were fitted only within the relevant training fold.

Three repeats of five outer folds and three inner folds shared fixed record assignments, evaluating prediction within the retained S355 dataset. MLPs had two 32-unit hyperbolic-tangent layers and used *L*-BFGS, at most 10,000 iterations and 100,000 function evaluations, and a tolerance of 0.0000001. Regularization was selected from {0.0001, 0.01, 1, 10} using concatenated inner out-of-fold RMSE, with ties favoring stronger regularization. B2 retained the original training-target standard deviation for scaling. For B3, $z$ denotes the standardized observed target and $p_{\mathrm{z}}$ the physical-baseline target on that same scale. Its quadratic soft-target loss was implemented through the exact blended-target equivalent $(z + \lambda p_{\mathrm{z}})/(1 + \lambda)$, with effective regularization divided by $1 + \lambda$. The legacy matrix retained 89 iteration warnings among 1,980 inner fits; selected inner fits and final outer fits had none.

Ridge used the same regularization grid and nested assignments as the MLP. GPR used a constant kernel multiplied by an automatic-relevance-determination radial basis kernel, plus white noise. Their respective bounds were [0.001, 1,000], [0.01, 100] and [0.00001, 10]. Targets were normalized, and kernel optimization used no additional restarts. B1 produced two outer and 16 inner length-scale warnings; B2 produced four inner warnings, and these fits were retained. S355 error was estimated as the mean of the three repeat RMSEs. The mismatch $\varepsilon_{\mathrm{p}}$ was the pooled out-of-fold RMSE of the fitted Sines–Basquin baseline, after normalization by each training fold's target standard deviation. This empirical proxy includes physical approximation, parameter estimation, measurement noise and unmodelled variation.

The supplemental S355 matrix fixed $\alpha_{\mathrm{S}} = 0.8$ and jointly selected $\lambda$ from $\{0, 0.01, 0.1, 1, 10\}$ and regularization within each outer training fold. It retained the existing three repeats, five outer folds and three inner folds. For each $\lambda$, regularization was selected by inner RMSE before outer refitting; outer test labels evaluated the resulting predictors. The 1,440 inner candidate fits retained 93 iteration warnings, while all 60 selected and 75 fixed-$\lambda$ outer fits had none.

## Fixed-candidate risk and calibration rules

All risk moments use a fixed output space and weighting. With $e = b - y$ and $d = p - b$, equation (2) gives $R(w) - R_0 = 2wC_{\Delta} + w^2D$, where $R_0 = \mathbb{E}[\|e\|^2]$, $C_{\Delta} = \mathbb{E}[e^{\mathrm{T}}d]$ and $D = \mathbb{E}[\|d\|^2]$. For $D > 0$, the optimal weight on [0, 1] is $\mathrm{clip}(-C_{\Delta}/D, 0, 1)$; clip restricts its argument to the stated interval. For an allowed weight $0 < w \leq 1$, risk decreases when $q > 0$ and $\mathrm{w} < 2q$; at $q = 1/2$, full use ties the baseline. If $D = 0$, the candidate equals the baseline and $q$ is undefined. When $R_0 > 0$ and $D > 0$, normalized alignment $A = -C_{\Delta}/\sqrt{(R_0D)}$ and relative amplitude $s = \sqrt{(D/R_0)}$ give $q = A/s$. S355 diagnostics use all 399 repeated out-of-fold rows and describe pooled squared risk; mean-repeat RMSE is reported separately.

For grouped tasks, we give each group's mean squared error and correction moments equal weight. Global calibration uses the calibration estimate $q_{\mathrm{cal}}$ to set $w = \mathrm{clip}(q_{\mathrm{cal}}, 0, 1)$. Conservative calibration first forms upper bounds $C_{\mathrm{U}}$ and $D_{\mathrm{U}}$ for the cross-moment and squared correction magnitude. Each bound is the group mean plus a Student’s $t$ multiplier times its standard error; the multiplier is the 0.975 quantile with $n - 1$ degrees of freedom, where $n$ is the number of calibration groups. The conservative weight is $w = \mathrm{clip}(-C_{\mathrm{U}}/D_{\mathrm{U}}, 0, 1)$. If fewer than four groups are available, or the denominator is non-positive at a tolerance of $10^{-15}$, we set $w = 0$. This construction is intended to temper the update when calibration uncertainty is high. Both strategies use one weight for the entire test fold, so $w = 0$ returns the fold to baseline predictions. We evaluate group outcomes after applying this shared weight. Local calibration divides groups into tertiles of calibration $D$ and estimates a separate weight in each bin containing at least four groups. Otherwise, it uses the global weight; test-bin assignment uses prediction differences and does not use test labels.

## Temperature-dependent curve evaluation

We retained groups with at least three distinct temperatures. Equilibrium hydrogen pressure comprised 293 records from 77 compositions; the target was the natural logarithm of equilibrium pressure, and inputs were retained numerical composition and temperature values. Liquid viscosity comprised 2,795 records from 309 canonical-SMILES molecular groups; inputs were temperature and source molecular descriptors, and the target was base-10 logarithmic viscosity. Glass viscosity comprised 17,584 records from 847 composition signatures, with temperature and composition as inputs and the source log-viscosity as the target.

We sorted the groups, shuffled them with seed 20261115 and divided them into five parts. In each of five cyclic rounds, part $k$ was held out for testing and the next part for calibration; the remaining three parts supplied training data. ExtraTrees used 400 trees for equilibrium pressure and 300 for viscosity, a minimum leaf size of 2, and all input features at each split. We projected each predicted group curve by least squares onto a constant plus $1000/T$, where $T$ is absolute temperature in kelvin. The projection used predictions and temperatures only, without test responses. For glass viscosity, this low-order projection is distinct from the source ViscNet model. We evaluated full, global, local and conservative correction strengths on the same endpoints.

## Source-Ni direction checks

The historical 30-point calibration-direction summary combines 15 curve-fold and 15 source-Ni endpoints. Source-Ni data contained 596 rows in 319 groups, defined by 14 recorded composition columns rounded to 10 decimal places. GroupKFold assigned five parts; in each round, one part was tested, the next cyclic part was used for calibration, and the remaining three supplied training data. A basic ExtraTrees model used the 14 composition variables, temperature and stress. A feature candidate used all 24 source predictors, including supplied metallurgy descriptors; physical-only and residual candidates used the temperature–stress basis and residual procedure described below. ExtraTrees used 300 trees, minimum leaf size 2, all features and seed 20261115. We recomputed group moments from fixed calibration and test predictions using equal group weights. The supplied metallurgy features remain a historical sensitivity endpoint; their upstream derivation was not independently revalidated.

## Ni-superalloy transfer protocol

The original target contained 153 rows in 65 composition groups. We compared source and target compositions using the nine common solutes, excluding balance Ni. One target group differed from a source composition by no more than 0.1 wt.% for every solute. Removing that entire group excluded one row and left 152 records in 64 composition groups. Laboratory and heat identifiers are unavailable, so we treat the two published sources as related datasets that may share upstream experimental origins.

Inputs were Al, Co, Cr, Mo, Nb, Ni, Re, Ta, Ti and W concentrations in wt.%, temperature in °C and stress in MPa. We excluded non-common elements and did not renormalize the retained compositions. Source temperature and stress ranges were 927–1,200 °C and 70–345 MPa; target ranges were 950–1,150 °C and 100–400 MPa. The response was $\log_{10}(\text{life}/h)$, the base-10 logarithm of creep life in hours. ExtraTrees used 300 trees, minimum leaf size 2, all features and seed 20261115. The physical basis comprised $1000/T_{\mathrm{K}}$, $\log_{10}(\sigma/\text{MPa})$ and their product, where $\sigma$ is applied stress. $T_{\mathrm{K}}$ and $T_{\mathrm{C}}$ are the numerical temperatures in kelvin and degrees Celsius, respectively, related by $T_{\mathrm{K}} = T_{\mathrm{C}} + 273.15$. A StandardScaler followed by ridge regression with regularization coefficient 1 fitted source log-lifetime. An identically configured ExtraTrees model then learned the residual from all common inputs. The generic control replaced the physical basis with $T_{\mathrm{C}}$, stress and their product; both candidates used source data only.

We shuffled target composition groups into five parts. In each round, one part was tested and the next cyclic part was used for calibration; the other three target parts were not used. Each group was tested once and calibrated once. Source labels alone fitted prediction models, target calibration labels selected weights, and target test labels supplied performance measures and retrospective $q$ diagnostics. Source-only weights came from a separate five-fold composition-group out-of-fold evaluation. We fixed the conservative physical-residual comparison as the primary endpoint before analyzing target prediction errors. Full, global, local, source-only and matched-control comparisons were secondary; $G_{\mathrm{extra}}$ was then expressed using the common baseline denominator.

Five additional runs used assignment seeds $s_{\mathrm{seed}}$ = 20261115–20261119; source models were refitted and target groups reassigned in every run. Here $s_{\mathrm{seed}}$ denotes the random seed and is distinct from correction amplitude $s$. Baseline, physical-residual and generic-residual ExtraTrees models used random states $s_{\mathrm{seed}}$, $s_{\mathrm{seed}} + 17$ and $s_{\mathrm{seed}} + 31$, respectively. A separate common-seed sensitivity assigned $s_{\mathrm{seed}}$ to all three learners. Weight functions used calibration-group moments only; test labels were reserved for evaluation and retrospective diagnostics. The implementation reads target records before calculating these moments. Repeated analyses used Python 3.11.7, NumPy 1.26.4 and scikit-learn 1.4.2; the original Ni evaluation used Python 3.9.6, NumPy 2.0.2 and scikit-learn 1.6.1. We report original and repeated estimates separately; the common-seed sensitivity is a fresh refit.

### Material-condition decomposition

We partitioned target groups by mean stress using the fixed source-record median of 163.5 MPa, yielding 27 lower-stress and 37 higher-stress groups. Equal group weights defined stratum-level $R_0$, $C_\Delta$ and $D$, with $q = -\text{mean}(C_\Delta)/\text{mean}(D)$; mean denotes the arithmetic average over groups in the stratum. With varying calibrated weights, relative MSE reduction is $-2\text{mean}(wC_\Delta)/R_0 - \text{mean}(w^2D)/R_0$. The first term is the aligned benefit, and $\text{mean}(w^2\text{D})/R_0$ is the positive amplitude cost. We calculate RMSE gain as $100[1 - \sqrt{(1 - \text{benefit} + \text{cost})}]$ within each run before averaging, with benefit and cost expressed as fractions. This descriptive analysis does not separate stress from covarying temperature, composition or sampling conditions.

### Statistics and reproducibility

Bootstrap intervals resample evaluation records or groups while holding fitted predictions and calibration weights fixed. They therefore describe conditional comparisons within the retained evaluation and exclude uncertainty from retraining, hyperparameter selection and recalibration. We use paired percentile resampling throughout and do not base conclusions on significance probabilities. Digital-composite intervals use 100,000 resamples of the 500 complete test configurations, with seed 9009 and seed pairing preserved. Bonferroni-adjusted quantiles cover the 36 primary output endpoints at family level 0.05. MLP and generic-feature intervals use 3,000 resamples of the 133 original S355 records, keeping all repeat predictions for each record together. Ridge and GPR use 10,000 record resamples with seed 20261116. The S355 $G_{\text{extra}}$ interval uses the same 3,000 paired draws and recomputes $E_0$, $E_{\text{phys}}$, $E_{\text{ctrl}}$ and the common denominator in every draw. Primary MLP intervals are consistent across figures; secondary intervals are unadjusted.

Curve and Ni intervals use 5,000 paired material-group draws with seed 991. Group-balanced RMSE is the square root of mean within-group MSE; the same resampled groups determine baseline, physical and control risks, including $G_{\text{extra}}$. Because repeated folds share data and models, neither split repeats nor bootstrap draws represent independent physical experiments. Source tables, folds and numerical checks accompany the manuscript. We report absolute RMSE in each task's target space (Supplementary Table S8). For fatigue and creep, log-target RMSE gains quantify accuracy on the transformed scale; engineering assessment also requires errors in original lifetime units and application-specific tolerances.

Supplemental FNO intervals use 10,000 paired resamples of complete test configurations, keeping seed and budget predictions paired. The statistic is the mean of three seed-specific gains, with each seed's denominator recomputed. Supplemental S355 intervals use 3,000 original-record draws with repeats kept together; each Ni run uses 5,000 composition-group draws. These secondary intervals are conditional and unadjusted. Arithmetic means and sample standard deviations across the five Ni runs describe variation from refitting, reassignment and recalibration. Because runs reuse the same groups, they are not five independent materials experiments. Supplementary Data 8 (PDF, D24–D35) provides the supplemental gain estimates, model-selection diagnostics and training trajectories. The fitted supplemental models, retained input data and training programs accompany the reproducibility code.

## Data and code availability

The study employs published datasets covering digital composites, S355 fatigue, temperature-dependent properties, and Ni-superalloy creep. The retained sample sizes, source articles, and corresponding supplementary materials are listed in the Supplementary Information under "Data sources and supplementary data". Supplementary Data 8 (in PDF, "Consolidated final numerical results and source data") contains 36 processed result tables comprising 7,474 records, including all 5,554 extended-cap FNO training epochs. The reproducibility code—including the retained input data, training and analysis programs, frozen evaluation partitions, and fitted supplemental models—will be made publicly available upon acceptance of the paper.

# Author contributions

X. Chen conceived the project and designed the research with the help of P. Liu. X. Chen performed the calculations. P. Liu and X.-Q. Chen supervised the project. D. Cao, T. Guo, Z. Wang, and Y. Sun contributed to data curation and participated in discussions. X. Chen and P. Liu wrote the manuscript with inputs from other authors. All authors commented on the manuscript.

# Funding

This work is supported by the National Natural Science Foundation of China (Grants No. 52541105 and No. 52422112) and the Strategic Priority Research Program of Chinese Academy of Sciences (Grant No. XDA041040402).

# Competing interests

The authors declare no competing interests.

# Supplementary Information to

# Benefits and limits of physical priors in materials property prediction: a calibration framework

Xi Chen[1,2,*], Dan Cao[3,1], Tai Guo[1,2], Zhilei Wang[4], Yan Sun[1,2], Xing-Qiu Chen[1,2,*], and Peitao Liu[1,2,*]

[1] School of Materials Science and Engineering, University of Science and Technology of China, Shenyang 110016, China

[2] Shenyang National Laboratory for Materials Science, Institute of Metal Research, Chinese Academy of Sciences, Shenyang 110016, China

[3] School of Materials Science and Engineering, Dalian University of Technology, Dalian, 116024, China

[4] Beijing Laboratory of Metallic Materials and Processing for Modern Transportation, Institute for Advanced Materials and Technology, University of Science and Technology Beijing, Beijing, 100083, China

*Corresponding author: cx525cx2023@126.com; xingqiu.chen@imr.ac.cn; ptliu@imr.ac.cn

## Supplementary methods and notation

This Supplementary Information provides the definitions, evaluation context and numerical records needed to interpret the results independently. The study combines controlled digital-composite fields (3,350 configurations, each represented on a $48 \times 48$ grid), multiaxial-fatigue prediction for 133 S355 records, three temperature-dependent property datasets (77 hydrogen-pressure compositions, 309 liquid-viscosity molecules and 847 glass compositions), and transfer between related Ni-superalloy creep datasets (596 source records in 319 composition groups and 152 target records in 64 groups). Where group identifiers are available, evaluation and resampling preserve composition or material groups so that repeated measurements are not treated as independent samples.

The Fourier neural operator (FNO), multilayer perceptron (MLP) and Gaussian-process regression (GPR) are the principal learners. In the digital-composite tests, A0 denotes the data-only FNO, A1 the soft constitutive constraint and A2 hard constitutive coupling. In the S355 tests, B0 denotes the raw-stress MLP, B1 the MLP with a Sines-style feature, B2 residual learning from a Sines–Basquin baseline and B3 the soft-target model. The Sines coefficient $\alpha_S$ weights the mean normal-stress contribution; $\alpha_S = 0.8$ is the reference value. The soft-target parameter $\lambda$ controls the strength of the target penalty, and $\lambda = 0$ recovers the data-only model. In constitutive tests, $\nu$ is Poisson’s ratio and $n$ is the number of training configurations; the reference plane-strain value is $\nu = 0.33$. The field symbols $\sigma$ and $\varepsilon$ denote stress and strain. RMSE is the root-mean-square error, MSE is the mean squared error, and group-balanced RMSE is the square root of the equally weighted mean of group-level MSEs. OOF means out-of-fold: each prediction is made for a record or group excluded from the corresponding model fit.

For each matched comparison, $E_0$ is the error of the data-only baseline, $E_{phys}$ is the error of the physical scheme and $E_{ctrl}$ is the error of the selected generic control; all three use the same target, test units and aggregation rule. The total gain, $G_{total} = 100(E_0 - E_{phys})/E_0$, is the percentage reduction relative to the baseline. The extra gain, $G_{extra} = 100(E_{ctrl} - E_{phys})/E_0$, is the additional reduction relative to that control, expressed in percentage points of the same baseline error. Positive values indicate lower error for the physical scheme. These measures distinguish improvement by the complete modelling scheme from improvement associated with its selected physical form.

The correction diagnostics are defined for fixed predictions. For target $y$, baseline prediction $b$ and candidate prediction $p$, the baseline error is $e = b - y$ and the correction is $d = p - b$. Angle brackets denote an average under the stated evaluation weights. The baseline squared risk is $R_0 = \langle e^T e \rangle$, the error–correction cross-moment is $C_\Delta = \langle e^{\mathrm{T}} d \rangle$, and the correction magnitude is $D = \langle d^{\mathrm{T}} d \rangle$. Applying a common weight $w$ gives $R(w) = R_0 + 2wC_\Delta + w^2D$; therefore, the reduction in squared risk is $-2wC_\Delta - w^2D$. When $D$ is positive, $q = -C_\Delta/D$ is the unconstrained risk-minimizing weight. The normalized alignment $A = -C\Delta/\sqrt{(R_0D)}$ and relative amplitude $s = \sqrt{(D/R_0)}$ separate correction direction from size, with $q = A/s$. In these definitions, $q$ describes fixed predictions retrospectively; $q_{\mathrm{cal}}$ is estimated from separate calibration groups before evaluation on held-out groups. Full use corresponds to $w = 1$, while calibrated strategies restrict $w$ to [0, 1]; $w = 0$ returns predictions to the baseline. The italic $s$ here denotes correction amplitude; the table heading “Seed $s$” uses $s$ for a random-number seed.

All confidence intervals in this Supplementary Information are conditional paired bootstrap intervals unless stated otherwise. Each draw resamples the same records or groups for the baseline, physical and control predictions, while holding fitted predictions and calibration weights fixed; thus, the intervals quantify evaluation-sample uncertainty but do not include model refitting, hyperparameter-selection or recalibration uncertainty. Repeated Ni runs separately assess sensitivity to source refitting and target-group reassignment; their between-run standard deviations describe this analysis variation, not five independent materials experiments. Test-set $q$ values are retrospective diagnostics and are not used to select weights. The related-source transfer therefore supports an operationally audited, material-specific assessment rather than a claim of fully independent external validation.

# Supplementary results

## S1. Controlled coupling and output projection

The controlled comparison contains six constitutive settings at each of three training-set sizes. Supplementary Table S1 reports all reference-setting seed gains. The positive mean strain result at 1,800 training configurations includes one negative seed. Supplementary Fig. S1 compares trained hard coupling with deterministic projection of the baseline output. Projection gives small positive gains at every training-set size, whereas the trained interface changes sign. The comparison supports dependence on the route of enforcement within the frozen protocol.

## S2. Prior mismatch and learner sensitivity

For Sines coefficients 0.4, 0.8 and 1.2, physical-baseline RMSEs are 0.256124, 0.336188 and 0.466686 in log10 life. The corresponding dimensionless prior-mismatch values are 0.433173, 0.569790 and 0.791757; prior mismatch is the physical baseline’s out-of-fold RMSE divided by the standard deviation of the training targets. Feature gains remain positive across these values. Supplementary Table S2 gives the reference-interface and learner summaries, and Supplementary Data 2 provides the complete coefficient sensitivity and frozen out-of-fold predictions.

## S3. Direction and intervention strength

The six learner–interface diagnostics in Supplementary Table S3 span rejected-direction, weakening and full-use regions of the fixed quadratic risk. The unconstrained q may exceed one even when use is restricted to [0, 1]. These quantities describe frozen predictions using observed labels. Their use in deployment requires estimates from a separate calibration set and an assessment of transfer stability.

Supplementary Fig. S2 includes all full, global, local and conservative curve strategies. In the glass task, the full inverse-temperature projection is harmful on average, while all three calibrated strategies have positive mean gains. The conservative gain is 0.421%, smaller than global weakening at 0.803%. Equilibrium-pressure and liquid-viscosity full gains are positive; their conservative gains are 0.077% and 0.639%. Complete values and intervals are in Supplementary Table S4.

## S4. Candidate direction agreement and transfer trade-offs

Across the historical curve and source-Ni endpoints, 26 of 30 fold-level checks agree between calibration and test on whether full use improves squared risk. The related-source Ni transfer gives 5/5 agreement for the physical-residual endpoint, 5/5 for the matched generic residual and 1/5 for the physical-only endpoint. Thus, the combined criterion agrees on 11/15 endpoints, whereas an always-positive rule agrees on 13/15. Supplementary Fig. S3 displays all calibration–test pairs. These counts describe candidate direction agreement with shared folds and models.

The conservative physical-residual transfer has four active folds and returns test fold 3 entirely to the baseline. That fold has a shared weight of zero and contains all 13 unchanged groups. The remaining groups comprise 41 improvements and 10 deteriorations. Supplementary Table S6 compares group-level losses across strategies, and Supplementary Table S7 gives the five-fold weights. Full and global strategies yield larger mean gains, while the source-only extra gain crosses zero. Supplementary Fig. S4 and Table S5 report every strategy using the same denominator and group weighting. The matched control is a selected low-order generic trend; the extra contrast remains conditional on that choice.

## S5. Convergence and data lineage

The legacy S355 MLP matrix retains 89 inner iteration warnings among 1,980 fits; selected inner fits and final outer fits have none. GPR B1 has two outer and 16 inner kernel-bound warnings, and B2 has four inner warnings. The original FNO task archive records 164 budget terminations. The supplemental cap-sensitivity matrix extends 15 matched runs to a 720-epoch maximum with the original early-stopping rule. Historical diagnostics are retained in Supplementary Data 6; the extended matrix is supplied in Supplementary Data 7.

The Ni target excludes one near-overlapping composition group using the documented common-solute criterion. The retained target has 152 rows and 64 groups. Different source papers may share upstream experimental records, and row-level laboratory or heat identifiers are unavailable. Consequently, the evaluation provides related-source evidence after an operational composition-overlap audit.

## S6. Absolute errors and common-baseline gains

Supplementary Table S8 reports relative gains alongside absolute RMSEs in their target spaces. Global glass weakening recovers a positive gain from the harmful full projection, with the absolute error scale retained for every strategy. Fatigue and creep use log-lifetime targets; errors in original lifetime units and application-specific tolerances provide the basis for subsequent engineering assessment.

Supplementary Table S9 expresses the Sines-feature comparison with the selected generic feature using the common baseline error. The 3,000 draws bind original records and all their repeat predictions, recomputing the three errors and denominator in every draw. $G_{extra}$ is 6.730 percentage points, with a 95% paired interval of 1.468 to 11.857. The auxiliary control-normalized ratio has its denominator and interval reported separately.

## S7. Epoch-cap sensitivity

Supplementary Fig. S5 and Table S10 compare the original 360-epoch cap with the extended 720-epoch cap. Each effect is the mean of three seed-specific gains. Conditional 95% intervals bind complete test configurations across all seeds and both budgets. Supplementary Table S11 records actual and selected epochs for all 15 runs. The learning trajectories agree exactly over shared historical epochs. Supplementary Fig. S8 retains every training and validation trajectory, with no smoothing. All six aggregate gain directions were retained under the extended cap.

## S8. Nested soft-target selection

The joint $\lambda$–regularization selector chose $\lambda = 0$ in 11 outer folds, 0.01 in two and 0.1 in two. The selected soft-target gain was −0.225% (conditional 95% interval, −0.724% to 0.167%). Supplementary Fig. S6 and Table S12 show the entire fixed-$\lambda$ response alongside the selected result. The $\lambda = 0$ predictors coincide with the black-box baseline. B1 and B2 reproduce the corresponding reference-interface predictions. Saved outer models reproduce archived predictions to numerical precision; complete selection records accompany Supplementary Data 7.

## S9. Repeated transfer and seed assignment

Five source refits and target reassignments retained positive conservative physical total and extra gains. Their means were 7.934% and 2.934 percentage points, with between-run standard deviations of 2.202 and 1.171, respectively. A common-seed sensitivity also retained positive total and extra gains in every run, averaging 7.729% and 2.721 percentage points. Supplementary Table S13 gives each paired estimate and its conditional interval. These new fits are reported separately from the original Fig. 6 evaluation.

Supplementary Table S14 gives each physical strategy’s group outcomes. Across the five runs, full and global mixing averaged 34.536% and 34.080% gain. Conservative mixing reduced the observed maximum group MSE increase in each matched run. The physical residual had 25/25 calibration–test direction agreements, all positive/positive. The generic residual had 21/25 agreements and the physical-only endpoint 7/25. The all-positive physical pairs assess stability of the beneficial direction; the mixed-direction candidates retain the information needed to examine disagreements.

## S10. Stress conditions and risk decomposition

Figure 7 and Supplementary Table S15 connect the source-defined stress partition to the correction moments. For each run and stratum, the aligned benefit minus the amplitude cost equals the relative MSE reduction. The largest numerical identity error was below $1.2 \times 10^{-15}$. Ratios and square-root transforms were evaluated within each run before taking arithmetic means. The strata share refitted source models and can overlap in temperature and composition. Their descriptive comparison quantifies correction geometry and gains within the specified stress strata.

# Supplementary Tables

**Supplementary Table S1 | Reference constitutive coupling across training seeds.** Entries are percentage reductions in stress and strain error. Means are the averages of the three seed-specific gains. Adjusted intervals for all settings are supplied in Supplementary Data 1.

| Training $n$ | Output | Seed 101 | Seed 202 | Seed 303 | Mean |
|---|---|---|---|---|---|
| 150 | Stress | -2.441 | -1.635 | -1.104 | -1.727 |
| 150 | Strain | -4.696 | -6.126 | -9.533 | -6.785 |
| 600 | Stress | 2.862 | 2.330 | 3.329 | 2.840 |
| 600 | Strain | -0.817 | -2.041 | -2.957 | -1.938 |
| 1800 | Stress | 3.121 | 9.363 | 5.899 | 6.128 |
| 1800 | Strain | -1.530 | 3.417 | 1.234 | 1.040 |

**Supplementary Table S2 | S355 absolute errors and interface gains at $\alpha_S = 0.8$.** MLP intervals use the primary 3,000 paired record draws; ridge and GPR use 10,000. All intervals are unadjusted 95% percentiles conditional on frozen out-of-fold predictions.

| Learner | Interface | Mean-repeat RMSE | Gain (%) | 95% interval (%) |
|---|---|---|---|---|
| MLP | B0 | 0.199709 | 0.000 | [0.000, 0.000] |
| MLP | B1 | 0.178149 | 10.796 | [5.366, 15.924] |
| MLP | B2 | 0.223534 | -11.930 | [-20.142, -4.963] |
| MLP | B3 | 0.225245 | -12.787 | [-24.426, -1.793] |
| MLP | B1_generic | 0.191589 | 4.066 | [-0.319, 8.636] |
| Ridge | B0 | 0.565276 | 0.000 | [0.000, 0.000] |
| Ridge | B1 | 0.237673 | 57.955 | [52.989, 62.486] |
| Ridge | B2 | 0.257899 | 54.376 | [49.805, 59.005] |
| GPR | B0 | 0.195191 | 0.000 | [0.000, 0.000] |
| GPR | B1 | 0.188910 | 3.218 | [-0.869, 7.350] |
| GPR | B2 | 0.197801 | -1.337 | [-4.200, 1.336] |

**Supplementary Table S3 | Fixed-candidate risk diagnostics.** Moments use 399 pooled repeated out-of-fold rows. Classification concerns the corresponding quadratic risk.

| Learner | Interface | $C\Delta$ | $D$ | $q$ |
|---|---|---|---|---|
| MLP | B1 | -0.006274 | 0.004411 | 1.422 |
| MLP | B2 | 0.000144 | 0.010187 | -0.014 |
| Ridge | B1 | -0.260013 | 0.256907 | 1.012 |
| Ridge | B2 | -0.209401 | 0.165703 | 1.264 |
| GPR | B1 | -0.003355 | 0.004350 | 0.771 |
| GPR | B2 | -0.001212 | 0.003479 | 0.348 |

**Supplementary Table S4 | Complete temperature-curve strategy comparison.** Gains and 95% conditional intervals use 5,000 paired material-group draws. Units are percentage reductions in group-balanced RMSE.

| Task | Strategy | Groups | Gain (%) | 95% interval (%) |
| --- | --- | --- | --- | --- |
| EquiP | full | 77 | 0.365 | [0.212, 0.608] |
| EquiP | global | 77 | 0.364 | [0.215, 0.602] |
| EquiP | local | 77 | 0.348 | [0.204, 0.578] |
| EquiP | conservative | 77 | 0.077 | [0.038, 0.137] |
| Liquid | full | 309 | 1.126 | [0.748, 1.675] |
| Liquid | global | 309 | 1.124 | [0.752, 1.673] |
| Liquid | local | 309 | 1.126 | [0.754, 1.674] |
| Liquid | conservative | 309 | 0.639 | [0.436, 0.941] |
| Glass | full | 847 | -8.645 | [-11.827, -5.852] |
| Glass | global | 847 | 0.803 | [0.287, 1.409] |
| Glass | local | 847 | 0.773 | [0.177, 1.470] |
| Glass | conservative | 847 | 0.421 | [0.226, 0.681] |

**Supplementary Table S5 | Ni total and matched-control extra gains.** Total gain is a percentage of baseline error; extra gain is in percentage points of that same baseline. Intervals use 5,000 paired draws of the 64 target composition groups and condition on fixed predictions and weights.

| Strategy | Total (%) | 95% interval (%) | Extra (pp) | 95% interval (pp) |
| --- | --- | --- | --- | --- |
| conservative | 5.861 | [3.802, 7.830] | 1.615 | [0.947, 2.485] |
| full | 35.430 | [25.825, 43.350] | 6.634 | [1.236, 14.413] |
| global | 34.646 | [25.347, 42.474] | 6.866 | [2.309, 13.075] |
| local | 34.253 | [24.680, 42.121] | 6.840 | [2.295, 12.816] |
| source_only | 26.341 | [20.326, 31.393] | -0.313 | [-4.087, 5.170] |

**Supplementary Table S6 | Ni strategy gains and observed group-level losses.** Every strategy uses the same 64 target composition groups. Maximum group loss is the largest increase in group MSE relative to baseline, in $[\log_{10}(\text{life/h})]^2$. Group counts describe outcomes after applying fold-level or local-bin weights.

| Strategy | Total gain (%) | Improved | Deteriorated | Unchanged | Maximum group MSE increase |
| --- | --- | --- | --- | --- | --- |
| conservative | 5.861 | 41 | 10 | 13 | 0.014479 |
| full | 35.430 | 49 | 15 | 0 | 0.063473 |
| global | 34.646 | 49 | 15 | 0 | 0.063473 |
| local | 34.253 | 46 | 13 | 5 | 0.060630 |
| source_only | 26.341 | 52 | 12 | 0 | 0.033329 |

**Supplementary Table S7 | Fold-level weights for the conservative Ni physical strategy.** Figure labels use folds 1–5. Every group in a test fold receives the same weight; fold 3 returns entirely to the baseline.

| Test fold | Physical weight w | Test groups | Fallback groups |
| --- | --- | --- | --- |
| 1 | 0.141516 | 13 | 0 |
| 2 | 0.429699 | 13 | 0 |
| 3 | 0.000000 | 13 | 13 |
| 4 | 0.194426 | 13 | 0 |
| 5 | 0.147404 | 12 | 0 |

**Supplementary Table S8 | Absolute errors for the principal comparisons.** Curves and Ni use group-balanced RMSE; S355 uses mean-repeat RMSE. Reduction is $E_0 - E_{\mathrm{phys}}$; negative values indicate an error increase.

| Task and strategy | Target space | Baseline RMSE | Scheme RMSE | RMSE reduction |
| --- | --- | --- | --- | --- |
| EquiP, full | ln equilibrium pressure | 1.025257 | 1.021517 | 0.003740 |
| Liquid, full | $\log_{10}$ viscosity | 0.189846 | 0.187708 | 0.002137 |
| Glass, global | source log viscosity | 0.917213 | 0.909850 | 0.007363 |
| Glass, full | source log viscosity | 0.917213 | 0.996502 | -0.079289 |
| S355, MLP B1 | $\log_{10}$ fatigue life | 0.199709 | 0.178149 | 0.021560 |
| Ni, conservative | $\log_{10}(\mathrm{life/h})$ | 0.380545 | 0.358240 | 0.022305 |

**Supplementary Table S9 | S355 common-baseline gains and the auxiliary control-normalized contrast.** The physical scheme is the MLP Sines feature at $\alpha_{\mathrm{S}} = 0.8$, and the selected control is the generic stress feature with the same added dimension. Intervals use 3,000 paired draws of 133 original records, conditional on fixed out-of-fold predictions, with the denominator recomputed in each draw.

| Contrast | Denominator | Estimate | 95% interval | Unit |
| --- | --- | --- | --- | --- |
| $G_{\mathrm{total}}$ | $E_0$ | 10.796 | [5.366, 15.924] | % |
| $G_{\mathrm{ctrl}}$ | $E_0$ | 4.066 | [-0.319, 8.636] | % |
| $G_{\mathrm{extra}}$ | $E_0$ | 6.730 | [1.468, 11.857] | pp |
| Control-normalized | $\mathrm{E}_{\mathrm{ctrl}}$ | 7.015 | [1.541, 12.132] | % |

**Supplementary Table S10 | Paired epoch-cap effects.** Gains are percentages; change intervals are percentage points. All 95% intervals are conditional paired percentiles over 500 configurations and three bound seeds.

| $n$ | $\nu$ | Field | 360 gain | 720 gain | 720 interval | Change interval |
|---|---|---|---|---|---|---|
| 150 | 0.33 | sigma | -1.727 | -1.732 | [-2.406, -1.061] | [-0.029, 0.019] |
| 150 | 0.33 | epsilon | -6.785 | -6.699 | [-7.051, -6.344] | [0.066, 0.106] |
| 1800 | 0.33 | sigma | 6.128 | 6.147 | [4.855, 7.409] | [-0.085, 0.129] |
| 1800 | 0.33 | epsilon | 1.040 | 1.154 | [0.552, 1.788] | [0.076, 0.153] |
| 1800 | 0.30 | sigma | -2.718 | -2.718 | [-4.118, -1.305] | [2.26e-06, 1.03e-05] |
| 1800 | 0.30 | epsilon | -2.177 | -2.177 | [-2.824, -1.483] | [-5.78e-06, -1.36e-06] |

**Supplementary Table S11 | Actual and selected training epochs.** Each row is one paired initialized task; all other protocol components are shared.

| Model | Prior $\nu$ | $n$ | Seed | Old run | New run | Old best | New best |
|---|---|---|---|---|---|---|---|
| A0 | none | 150 | 101 | 360 | 584 | 359 | 554 |
| A0 | none | 150 | 202 | 360 | 485 | 356 | 455 |
| A0 | none | 150 | 303 | 360 | 505 | 352 | 475 |
| A0 | none | 1800 | 101 | 283 | 283 | 253 | 253 |
| A0 | none | 1800 | 202 | 166 | 166 | 136 | 136 |
| A0 | none | 1800 | 303 | 284 | 284 | 254 | 254 |
| A2 | 0.30 | 1800 | 101 | 212 | 212 | 182 | 182 |
| A2 | 0.30 | 1800 | 202 | 179 | 179 | 149 | 149 |
| A2 | 0.30 | 1800 | 303 | 351 | 351 | 321 | 321 |
| A2 | 0.33 | 150 | 101 | 360 | 567 | 360 | 537 |
| A2 | 0.33 | 150 | 202 | 360 | 501 | 355 | 471 |
| A2 | 0.33 | 150 | 303 | 360 | 602 | 354 | 572 |
| A2 | 0.33 | 1800 | 101 | 220 | 220 | 190 | 190 |
| A2 | 0.33 | 1800 | 202 | 211 | 211 | 181 | 181 |
| A2 | 0.33 | 1800 | 303 | 360 | 404 | 356 | 374 |

**Supplementary Table S12 | Fixed and nested soft-target weights.** Regularization is selected within the inner folds for every fixed $\lambda$. The nested row jointly selects $\lambda$ and regularization. Intervals bind three predictions for each of 133 original records.

| $\lambda$ / selection | RMSE | Gain (%) | 95% interval (%) |
|---|---|---|---|
| 0 | 0.199709 | 0.000 | [0.000, 0.000] |
| 0.01 | 0.199565 | 0.072 | [-0.180, 0.327] |
| 0.1 | 0.200659 | -0.476 | [-2.933, 1.949] |
| 1 | 0.225245 | -12.787 | [-24.426, -1.793] |
| 10 | 0.313333 | -56.895 | [-80.146, -36.664] |
| Nested | 0.200158 | -0.225 | [-0.724, 0.167] |

**Supplementary Table S13 | Repeated conservative Ni transfer.** Primary uses learner random states $s_{\text{seed}}$, $s_{\text{seed}} + 17$ and $s_{\text{seed}} + 31$; Common uses $s_{\text{seed}}$ for all learners. Each interval uses 5,000 paired draws of 64 composition groups. Total gain is in percent and extra gain in common-baseline percentage points.

| Matrix | Seed $s$ | Total (%) | Total interval | Extra (pp) | Extra interval |
|---|---|---|---|---|---|
| Primary | 20261115 | 6.382 | [4.407, 8.367] | 1.676 | [0.368, 3.296] |
| Primary | 20261116 | 8.458 | [5.062, 11.742] | 3.357 | [1.731, 4.846] |
| Primary | 20261117 | 10.458 | [6.742, 13.421] | 4.151 | [2.499, 5.592] |
| Primary | 20261118 | 5.040 | [2.762, 7.350] | 1.701 | [0.752, 2.684] |
| Primary | 20261119 | 9.333 | [6.046, 12.168] | 3.786 | [2.675, 4.745] |
| Common | 20261115 | 6.176 | [4.136, 8.133] | 1.828 | [1.117, 2.744] |
| Common | 20261116 | 8.044 | [4.923, 11.242] | 3.356 | [1.834, 4.784] |
| Common | 20261117 | 10.497 | [6.928, 13.335] | 3.663 | [2.509, 4.625] |
| Common | 20261118 | 5.647 | [3.395, 8.105] | 2.397 | [1.269, 3.474] |
| Common | 20261119 | 8.279 | [5.203, 10.790] | 2.358 | [1.455, 3.153] |

**Supplementary Table S14 | Physical-transfer gains and composition-group outcomes.** Improved, deteriorated and unchanged counts sum to 64. Maximum increase is measured in squared $\log_{10}(\text{life/h})$.

| Seed | Strategy | Gain (%) | Improved | Worse | Unchanged | Max MSE increase |
|---|---|---|---|---|---|---|
| 20261115 | full | 34.114 | 49 | 15 | 0 | 0.088099 |
| 20261115 | global | 33.666 | 49 | 15 | 0 | 0.088099 |
| 20261115 | conservative | 6.382 | 41 | 10 | 13 | 0.006394 |
| 20261116 | full | 34.915 | 49 | 15 | 0 | 0.067493 |
| 20261116 | global | 33.448 | 50 | 14 | 0 | 0.067493 |
| 20261116 | conservative | 8.458 | 29 | 9 | 26 | 0.012976 |
| 20261117 | full | 33.835 | 51 | 13 | 0 | 0.073878 |
| 20261117 | global | 33.835 | 51 | 13 | 0 | 0.073878 |
| 20261117 | conservative | 10.458 | 44 | 8 | 12 | 0.011805 |
| 20261118 | full | 35.187 | 51 | 13 | 0 | 0.069207 |
| 20261118 | global | 35.187 | 51 | 13 | 0 | 0.069207 |
| 20261118 | conservative | 5.040 | 43 | 8 | 13 | 0.004912 |
| 20261119 | full | 34.628 | 49 | 15 | 0 | 0.084026 |
| 20261119 | global | 34.265 | 50 | 14 | 0 | 0.084026 |
| 20261119 | conservative | 9.333 | 54 | 10 | 0 | 0.006447 |

**Supplementary Table S15 | Stress-stratified correction decomposition.** Values are mean ± one sample s.d. over five runs. The threshold is 163.5 MPa; lower and higher strata contain 27 and 37 composition groups. Nonlinear operations precede run averaging.

| Quantity | Lower stress | Higher stress |
|---|---|---|
| $q$ | 1.332 ± 0.043 | 1.409 ± 0.058 |
| $A$ | 0.809 ± 0.017 | 0.780 ± 0.008 |
| $s$ | 0.607 ± 0.011 | 0.554 ± 0.018 |
| $D/R_0$ | 0.369 ± 0.013 | 0.307 ± 0.020 |
| Mean $w$ | 0.187 ± 0.054 | 0.179 ± 0.051 |
| Aligned benefit (%) | 15.253 ± 9.308 | 17.569 ± 6.413 |
| Amplitude cost (%) | 1.994 ± 2.003 | 1.747 ± 0.764 |
| MSE gain (%) | 13.258 ± 7.323 | 15.823 ± 5.694 |
| RMSE gain (%) | 6.934 ± 4.025 | 8.295 ± 3.131 |

# Data sources and Supplementary Data

The counts below refer to the data analyzed in this study. The cited articles are the original dataset publications; all numbered references are given in the main manuscript.

**Digital-composite stress and strain fields:** 3,350 configurations, each on a 48 x 48 grid; 500 held-out test configurations. Source: Rashid et al. (2022). Learning the stress-strain fields in digital composites using Fourier neural operator. iScience 25, 105452 (2022). https://doi.org/10.1016/j.isci.2022.105452. Results are provided in Supplementary Data 1, 6 and 7; numerical summaries in Supplementary Data 8.

**S355 multiaxial fatigue:** 133 fatigue records; three repeated nested evaluations. Source: Layes and Tourki (2026). Hybrid physics-machine learning approach combining Gaussian process regression and Sines-style invariants for multiaxial fatigue life prediction of S355 steel. Results in Engineering 30, 110048 (2026). https://doi.org/10.1016/j.rineng.2026.110048. Results are provided in Supplementary Data 2, 3, 6 and 7; numerical summaries in Supplementary Data 8.

**Equilibrium hydrogen pressure:** 293 records from 77 compositions. Source: Verma and Joshi (2026). What drives property prediction for solid-state hydrogen storage? Data or smart features? International Journal of Hydrogen Energy 226, 154499 (2026). https://doi.org/10.1016/j.ijhydene.2026.154499. Results are provided in Supplementary Data 3; numerical summaries in Supplementary Data 8.

**Liquid viscosity:** 2,795 records from 309 molecular groups. Source: Chew et al. (2024). Advancing material property prediction: using physics-informed machine learning models for viscosity. Journal of Cheminformatics 16, 31 (2024). https://doi.org/10.1186/s13321-024-00820-5. Results are provided in Supplementary Data 3; numerical summaries in Supplementary Data 8.

**Glass viscosity:** 17,584 records from 847 compositions. Source: Cassar (2021). ViscNet: neural network for predicting the fragility index and the temperature-dependency of viscosity. Acta Materialia 206, 116602 (2021). https://doi.org/10.1016/j.actamat.2020.116602. Results are provided in Supplementary Data 3; numerical summaries in Supplementary Data 8.

**Ni-superalloy creep, source data:** 596 records from 319 composition groups. Source: Huang et al. (2023). An explainable machine learning model for superalloys creep life prediction coupling with physical metallurgy models and CALPHAD. Computational Materials Science 227, 112283 (2023). https://doi.org/10.1016/j.commatsci.2023.112283. Results are provided in Supplementary Data 3-5 and 7; numerical summaries in Supplementary Data 8.

**Ni-superalloy creep, target data:** 152 retained records from 64 composition groups after excluding one near-overlapping group. Source: Li et al. (2024). Uncertainty quantification in multivariable regression for material property prediction with Bayesian neural networks. Scientific Reports 14, 10543 (2024). https://doi.org/10.1038/s41598-024-61189-x. Results are provided in Supplementary Data 4, 5 and 7; numerical summaries in Supplementary Data 8.

# Supplementary Data descriptions

**Supplementary Data 1 | Digital-composite field evaluation.** Evaluation records for the 225-task FNO matrix, including errors on 500 held-out configurations, hard-coupling gains, projection comparisons and 108 adjacent soft-constraint comparisons. Source datasets: Rashid et al. (2022).

**Supplementary Data 2 | S355 fatigue predictions and interface comparisons.** Out-of-fold predictions and paired comparisons for 133 fatigue records evaluated over three split repeats, including Sines-coefficient sensitivity, physical-baseline mismatch, learner comparisons and common-baseline gain estimates. Source datasets: Layes and Tourki (2026).

**Supplementary Data 3 | Correction diagnostics and grouped property-curve evaluation.** Risk moments and calibrated comparisons for S355 fatigue, 77 hydrogen-pressure compositions, 309 liquid molecular groups, 847 glass compositions and 319 source-Ni composition groups. The records include 30

calibration-test direction checks and task-specific absolute errors. Source datasets: Layes and Tourki (2026); Verma and Joshi (2026); Chew et al. (2024); Cassar (2021); Huang et al. (2023).

**Supplementary Data 4 | Original Ni-superalloy transfer evaluation.** Predictions for 152 target records from 64 composition groups, 1,152 candidate-strategy group-risk records, fold-level calibration decisions, total and extra gains, and group-outcome counts. Source datasets: Huang et al. (2023); Li et al. (2024).

**Supplementary Data 5 | Paired resampling of Ni-transfer gains.** 25,000 bootstrap records, comprising 5,000 paired resamples of the 64 target composition groups for each of five correction strategies. Each draw retains baseline, physical and matched-control errors and their common-baseline gain contrasts. Source datasets: Huang et al. (2023); Li et al. (2024).

**Supplementary Data 6 | Convergence and model-selection diagnostics.** Convergence records for 225 FNO tasks, 89 S355 inner-fit warning records, and fold-level selection diagnostics for the Ridge and Gaussian-process comparisons. Source datasets: Rashid et al. (2022); Layes and Tourki (2026).

**Supplementary Data 7 | Extended training and repeated-transfer analyses.** Results from 15 extended-cap FNO runs, including all 5,554 training epochs; nested soft-target selection for 133 S355 records; five Ni source refits and target-group reassignments; common-seed sensitivity; and stress-stratified analyses of 27 lower-stress and 37 higher-stress target groups. Source datasets: Rashid et al. (2022); Layes and Tourki (2026); Huang et al. (2023); Li et al. (2024).

**Supplementary Data 8 | Consolidated final numerical results and source data.** 36 processed result tables containing 7,474 records, including 5,554 FNO training-epoch records, 1,152 Ni composition-group risk records and 768 summary and diagnostic records. The Excel workbook and companion PDF support Figures 1-7, Figures S1-S8 and Tables S1-S15; Figure 1 is schematic. Source datasets: Rashid et al. (2022); Layes and Tourki (2026); Verma and Joshi (2026); Chew et al. (2024); Cassar (2021); Huang et al. (2023); Li et al. (2024).

The accompanying reproducibility code contains the retained input datasets, training and analysis programs, frozen partitions and fitted supplemental models. Supplementary Data 1–7 contain the detailed computational results, while Supplementary Data 8 provides the consolidated numerical tables.

# Supplementary Figures

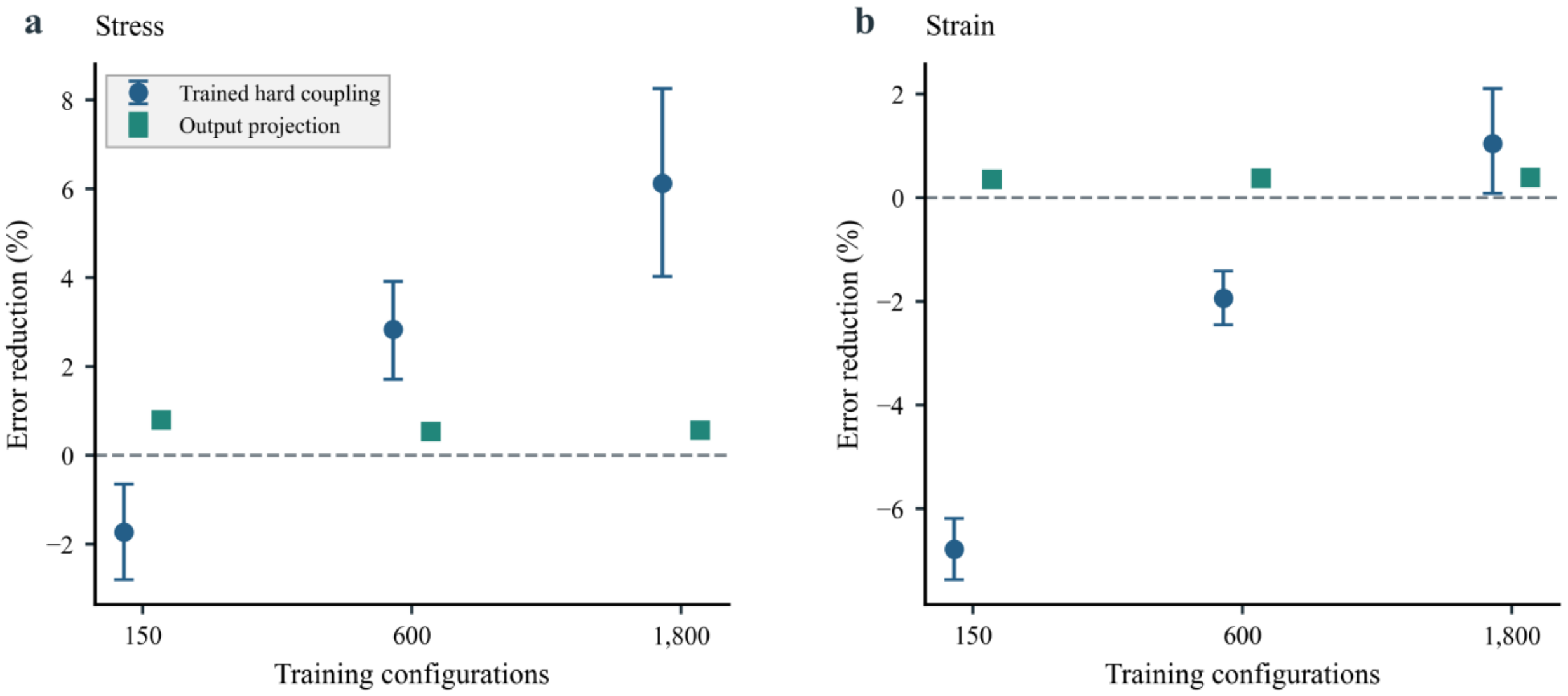

**Supplementary Figure S1 | Trained coupling and output projection have distinct responses.** **a**, Stress gains. **b**, Strain gains. Both use the reference plane-strain $\nu = 0.33$ and 500 complete test configurations at each training-set size. Points average three seed-specific gains. Trained-coupling intervals use the 36-endpoint Bonferroni adjustment; projection intervals are pointwise 95% intervals. Both are based on 100,000 paired configuration resamples conditional on fixed models. Interval widths therefore encode different multiplicity levels. The figure compares enforcement routes within the same frozen task.

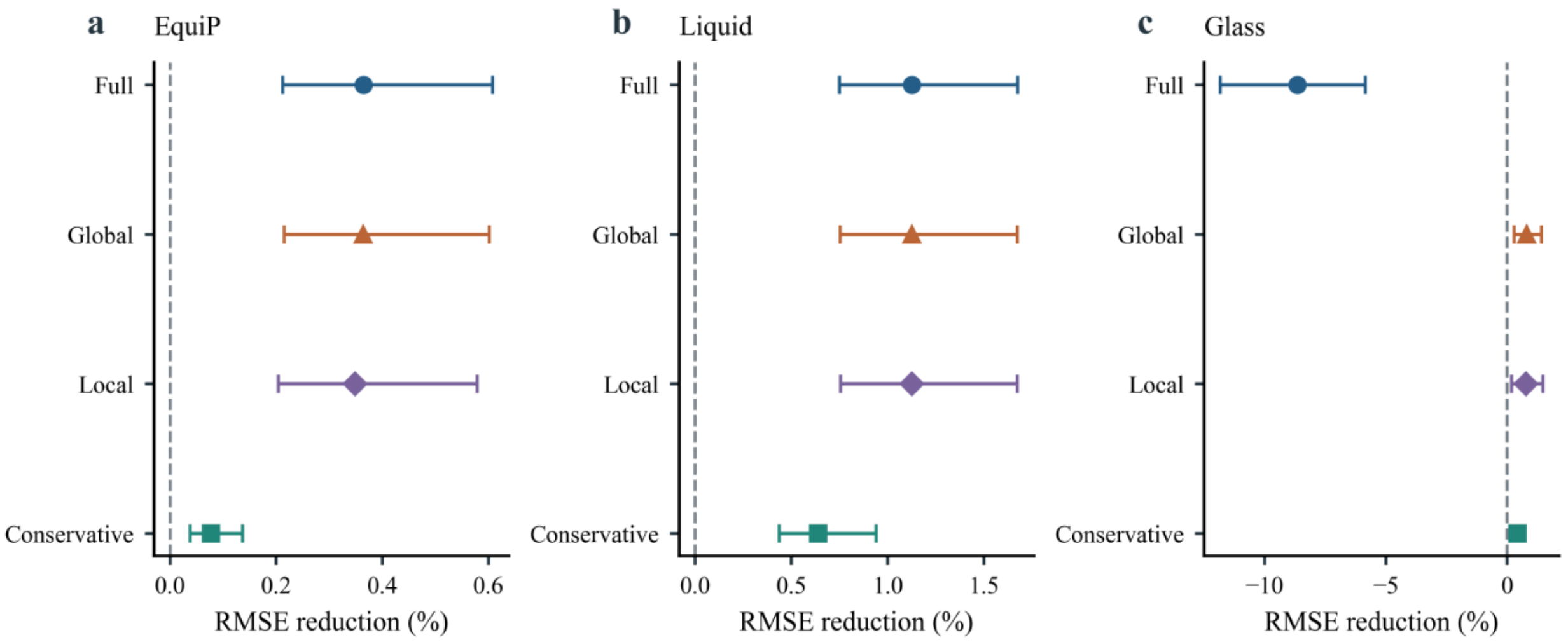

**Supplementary Figure S2 | All curve strategies retain the full endpoint for comparison.** Panels show equilibrium hydrogen pressure, liquid viscosity and glass viscosity. Points are group-balanced RMSE gains for full, global, local and conservative strategies. Intervals are unadjusted 95% percentiles from 5,000 paired group resamples conditional on fixed predictions and weights. Group counts are 77 compositions, 309 molecules and 847 compositions, respectively. Horizontal scales differ to retain the negative glass endpoint and the smaller positive gains. Dashed zero lines indicate the baseline.

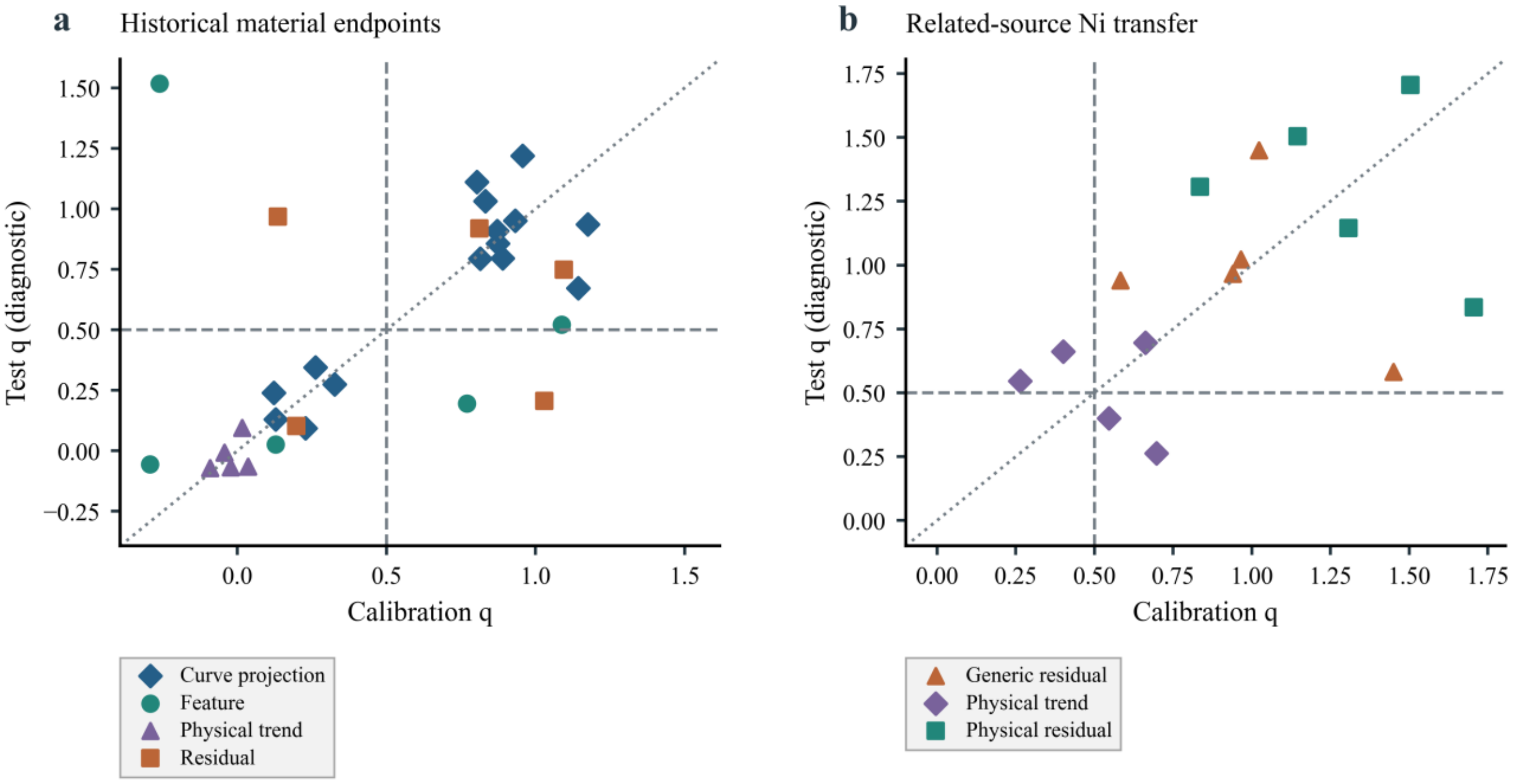

**Supplementary Figure S3 | Calibration–test direction agreement varies by candidate. a**, All 30 historical fold endpoints comprising three curve tasks and three source-Ni candidates. **b**, All 15 related-source Ni endpoints, including physical-only, physical-residual and matched generic residual candidates. Markers identify candidate types. Dotted diagonals indicate equality; dashed horizontal and vertical lines mark $q = 1/2$. Each point is one fold-specific moment ratio. Test values are retrospective diagnostics. Agreement is 26/30 in a and 11/15 in b; an always-positive rule agrees on 13/15 in **b**. Folds share data and models.

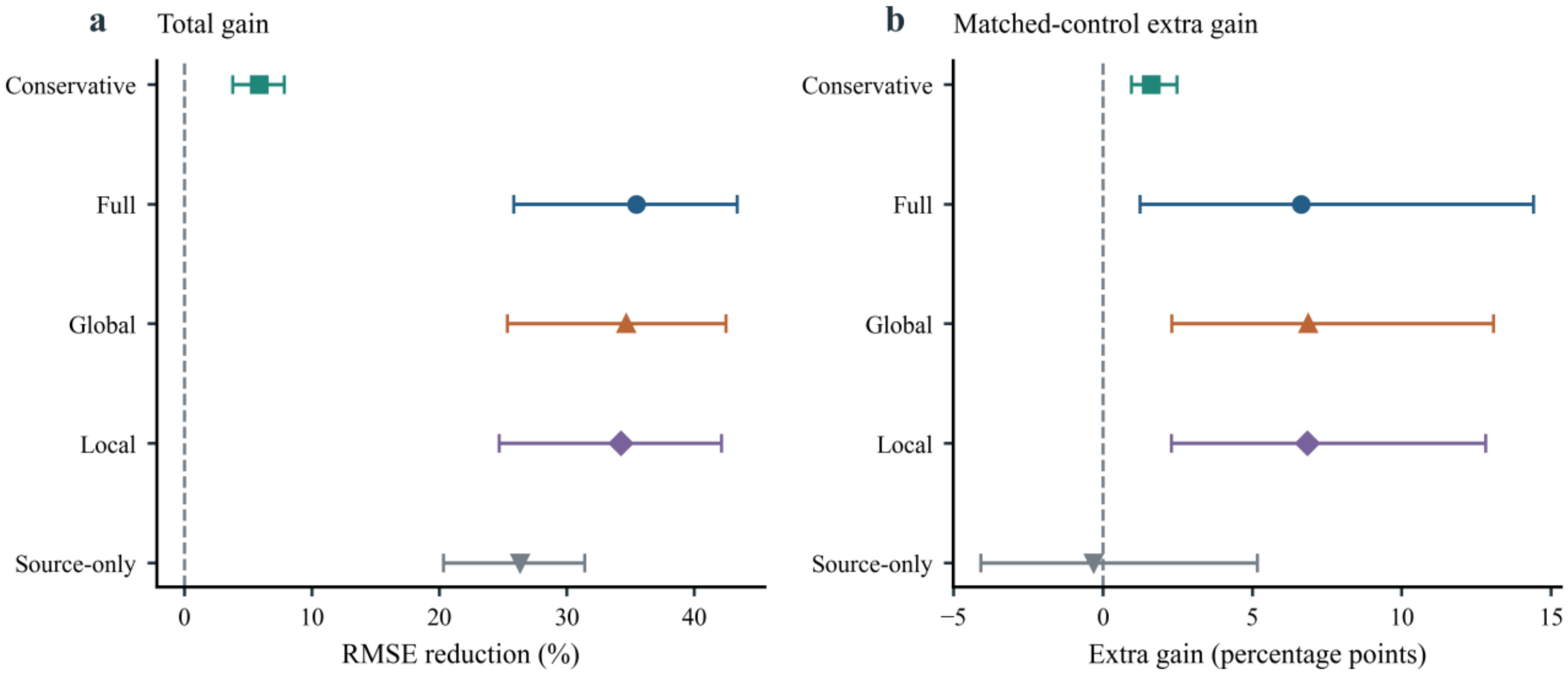

**Supplementary Figure S4 | Total improvement and extra value differ across transfer strategies. a**, Total gain against the black-box baseline. **b**, Extra gain against the matched generic control, using that same baseline denominator. Points and conditional 95% intervals use 5,000 paired resamples of 64 target composition groups containing 152 records. Conservative is the pre-specified primary total-gain strategy; the other contrasts are secondary and unadjusted. The source-only extra interval crosses zero despite a positive total gain.

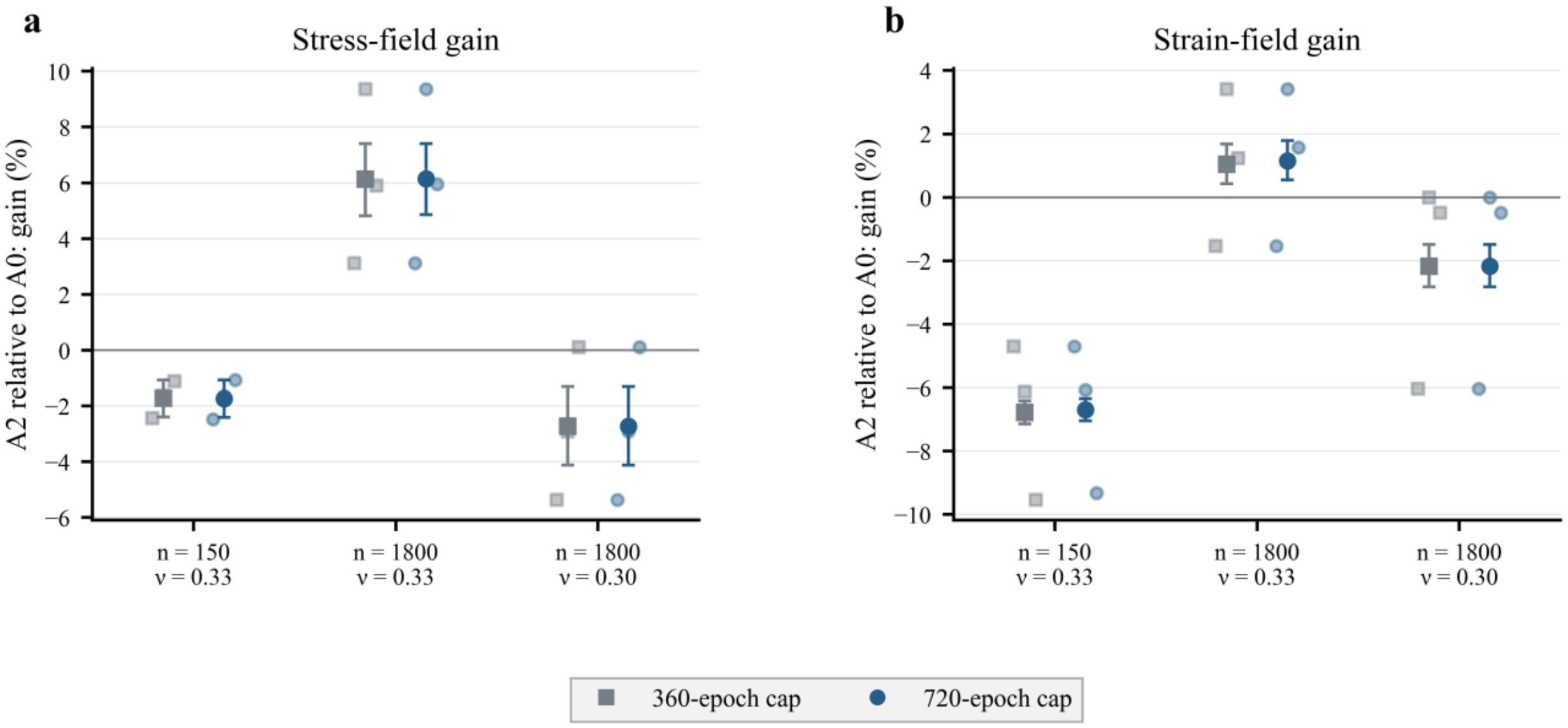

**Supplementary Figure S5 | Training-cap sensitivity of constitutive FNO gains.** **a**,**b**, Stress and strain gains of A2 relative to A0 at reference $\nu = 0.33$ with $n = 150$ and 1,800, and perturbed $\nu = 0.30$ with $n = 1,800$. Small markers show the three seed gains. Large markers show their mean with conditional 95% intervals from 10,000 paired configuration resamples, binding seeds and budgets. Grey squares and blue circles denote 360- and 720-epoch caps. Initialization, partitions, learning-rate schedule and early stopping are shared. Actual epochs are listed in Table S11.

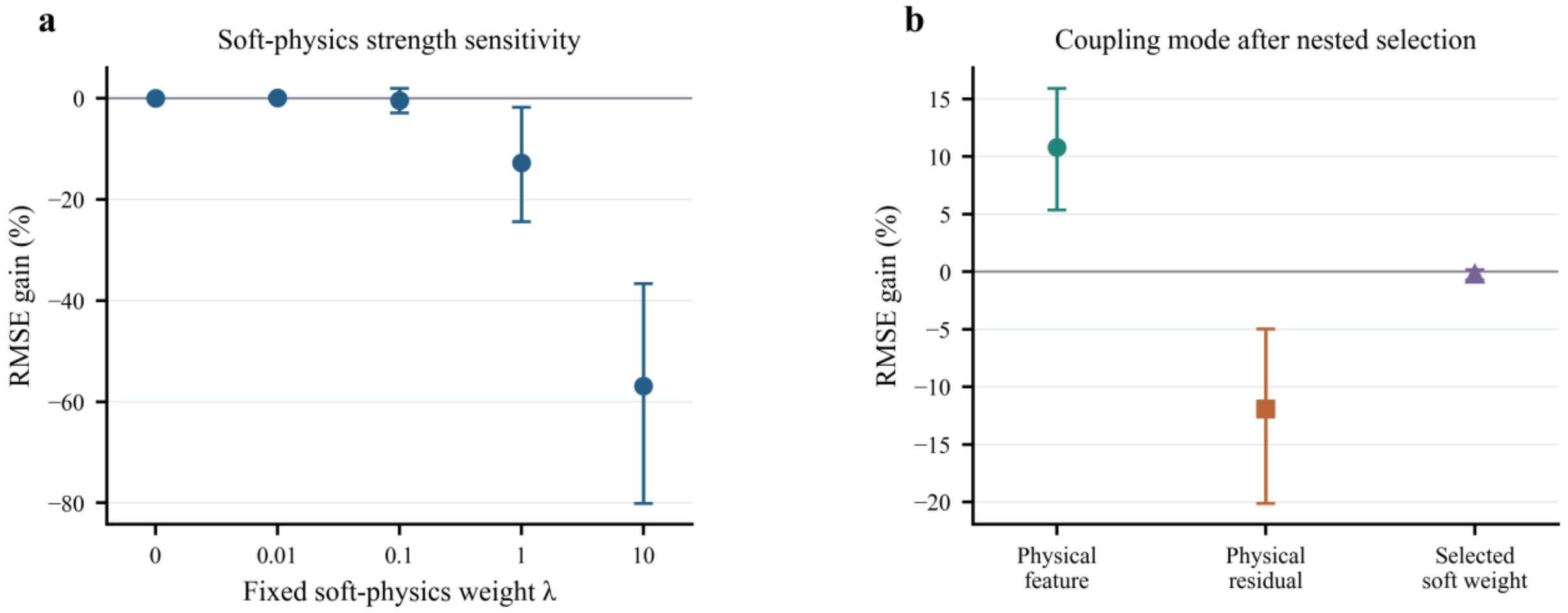

**Supplementary Figure S6 | Soft-target strength and S355 interface gains.** **a**, Fixed $\lambda$ with regularization selected by inner validation. **b**, Physical feature, residual and jointly selected soft weight relative to the black-box MLP. Points use mean repeat-level OOF RMSE over 133 records; intervals use 3,000 paired original-record resamples binding all three repeats. The nested selector chooses $\lambda = 0$ in 11/15 outer folds, 0.01 in 2/15 and 0.1 in 2/15. Outer outcomes evaluate the selected models.

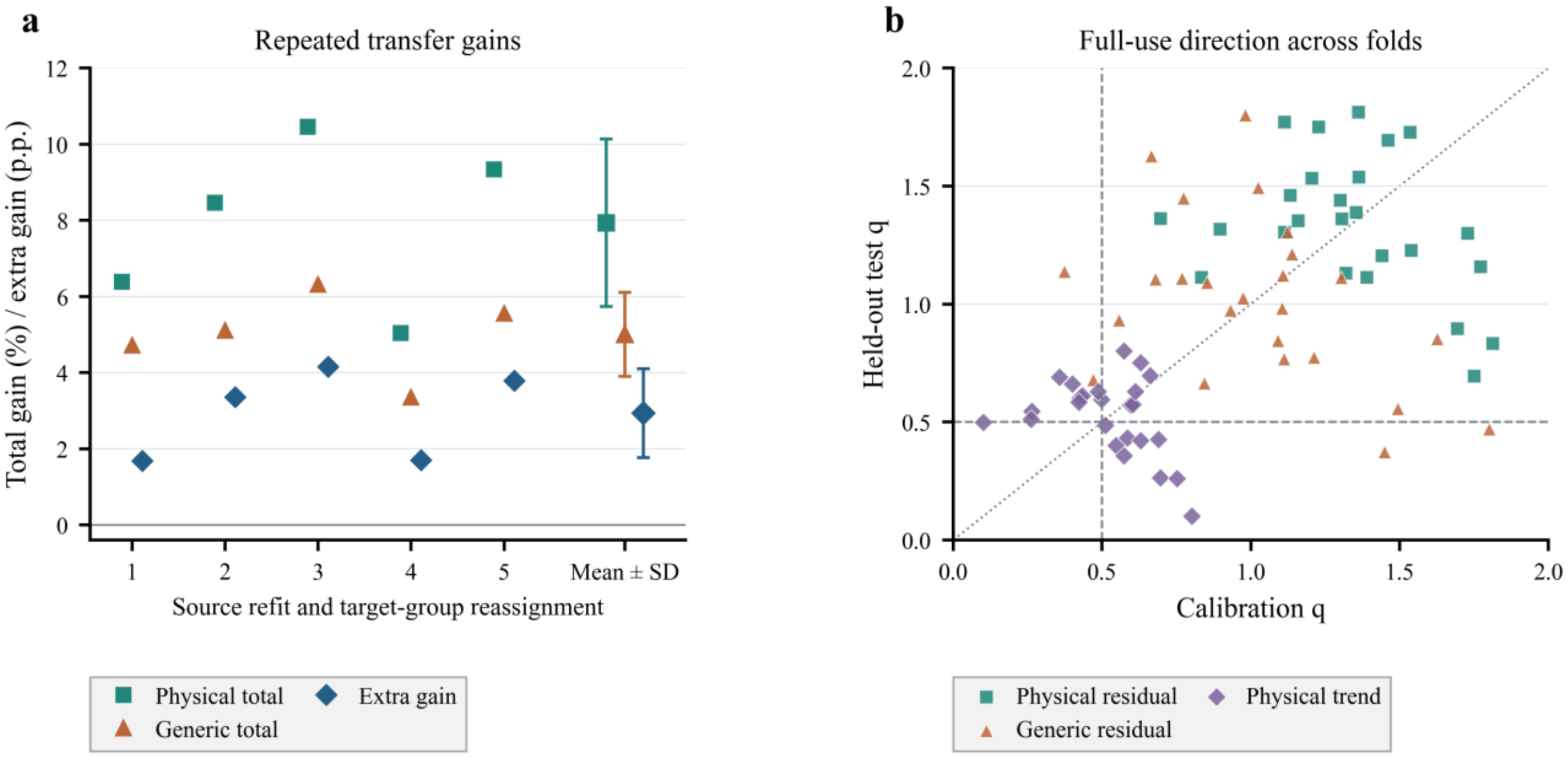

**Supplementary Figure S7 | Repeated Ni-transfer gains and correction directions.** **a**, Conservative physical total gain, matched generic gain and common-baseline extra gain for all five refitting and reassignment runs. The final markers show mean ± one between-run s.d. **b**, Calibration q and retrospective test q for all 25 run–fold pairs per candidate. Dashed lines mark $q = 1/2$; the dotted diagonal indicates equality. Physical-residual pairs are all positive/positive, generic residuals agree in 21/25 pairs, and physical-only predictions in 7/25. Each run uses the same 64 target composition groups.

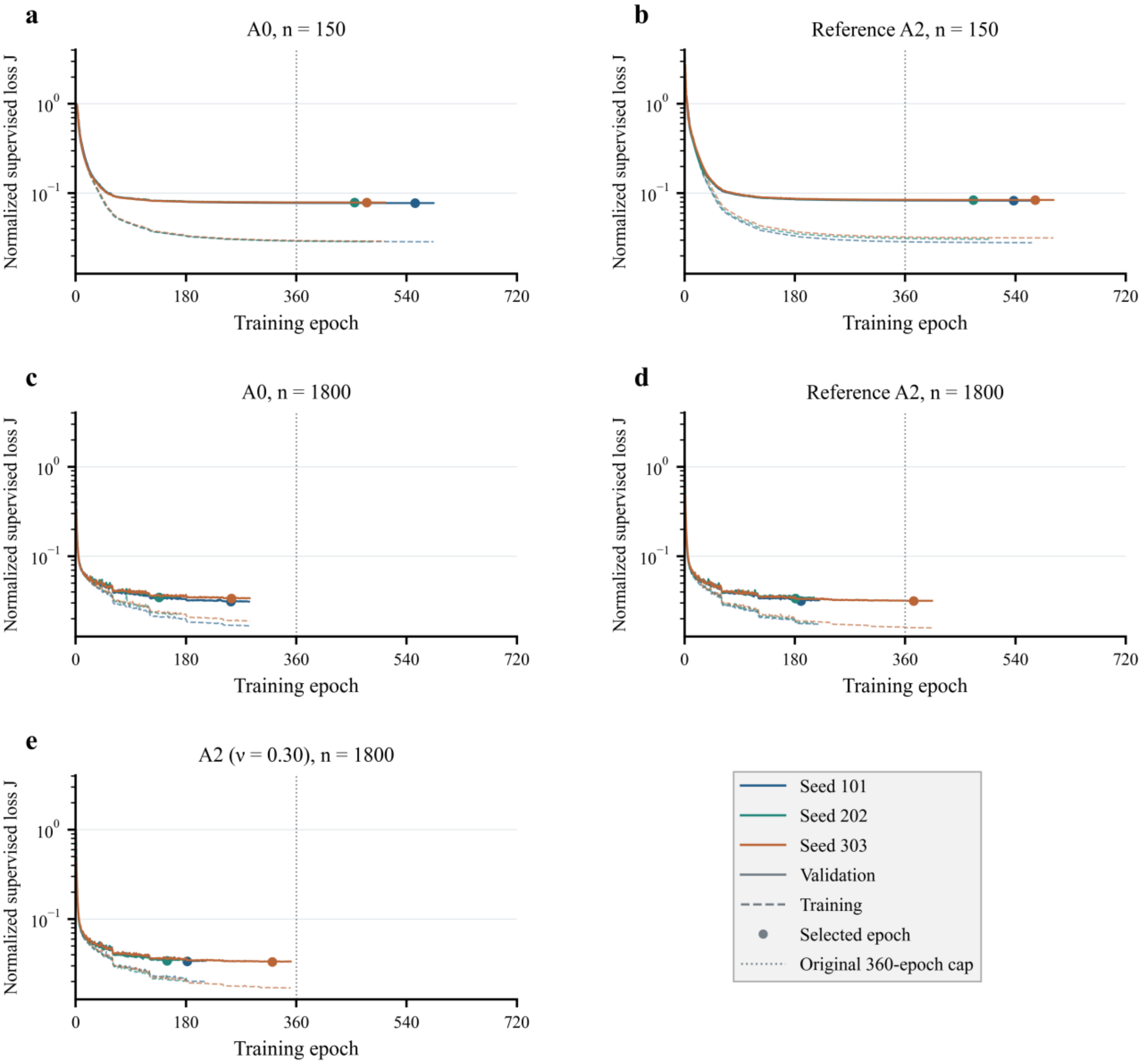

**Supplementary Figure S8 | All extended-cap learning trajectories.** **a**–**e**, Training and validation supervised losses for the five model/data conditions, each with three seeds. Colours identify seeds; solid and dashed lines denote validation and training losses. The logarithmic y scale is shared. Filled circles mark validation-selected epochs; dotted vertical lines mark the original 360-epoch cap. Curves end at actual early stopping and are neither smoothed nor extrapolated. Each trace represents one run, with all epoch values supplied as source data.